\documentclass[12pt,a4paper]{article}
\usepackage[top=2.6cm,bottom=2.6cm,left=2.7cm,right=2.7cm]{geometry}

\usepackage[T1]{fontenc}
\usepackage[utf8]{inputenc}
\usepackage[english]{babel}
\usepackage{amsmath,amssymb,mathtools}
\usepackage{bm}
\usepackage{graphicx}
\usepackage{booktabs}
\usepackage{multirow}
\usepackage{array}
\usepackage[font=small,labelfont=bf]{caption}
\usepackage[table]{xcolor}
\usepackage{enumitem}
\usepackage{adjustbox}
\usepackage{tikz}
\usetikzlibrary{arrows.meta,calc,fit}
\usepackage{url}
\usepackage{natbib}
\usepackage{hyperref}

\bibpunct{(}{)}{;}{a}{}{,}          

\definecolor{cirfA}{HTML}{6C757D}   \definecolor{cirfB}{HTML}{C1666B}
\definecolor{cirfC}{HTML}{1B4965}   \definecolor{cirfD}{HTML}{5C8001}
\definecolor{cirfE}{HTML}{E09F3E}

\newcommand{\X}{\mathcal{X}}
\newcommand{\Xs}{\mathcal{S}}
\newcommand{\R}{\mathbb{R}}
\newcommand{\E}{\mathbb{E}}
\newcommand{\Var}{\mathrm{Var}}
\newcommand{\Cov}{\mathrm{Cov}}
\newcommand{\KL}{\mathrm{KL}}
\newcommand{\Prob}{\mathbb{P}}
\newcommand{\1}{\mathbf{1}}
\newcommand{\bth}{\bm{\theta}}
\newcommand{\bphi}{\bm{\phi}}
\newcommand{\balpha}{\bm{\alpha}}
\newcommand{\bbeta}{\bm{\beta}}
\newcommand{\bmu}{\bm{\mu}}
\newcommand{\bSigma}{\bm{\Sigma}}
\newcommand{\iid}{\stackrel{\text{iid}}{\sim}}
\newcommand{\dto}{\stackrel{d}{\longrightarrow}}
\newcommand{\CIRF}{\textsc{cirf}}
\newcommand{\CIB}{\textsc{cib}}
\newcommand{\kspan}{$k$-\textsc{span}}
\DeclareMathOperator*{\argmax}{arg\,max}

\hypersetup{colorlinks=true, linkcolor=blue!55!black, citecolor=blue!55!black,
            urlcolor=blue!55!black, anchorcolor=black}

\begin{document}

\thispagestyle{empty}
\begin{center}
{\LARGE\bfseries Cross-impact random fields:\\[3pt]
Hierarchical Bayesian inference for discrete\\[3pt]
scenario distributions from expert panels\par}

\vspace{1.4em}
{\large Yuri Calleo\,$^{1,*}$ \quad Simone Di Zio\,$^{2}$\par}

\vspace{1.0em}
\begin{minipage}{0.88\textwidth}\centering\small
$^{1}$\, Department of Economics, Statistics and Business, Universitas Mercatorum,
Rome, Italy\\[2pt]
$^{2}$\,Department of Socio-Economic, Management and Statistical Studies, University ``G.~d'Annunzio''
of Chieti--Pescara, Pescara, Italy\\[6pt]
$^{*}$\,Corresponding author. E-mail:
\href{mailto:yuri.calleo@unimercatorum.it}{yuri.calleo@unimercatorum.it}\\[2pt]
ORCID: Y.~Calleo \texttt{0000-0002-0190-6061}; \ S.~Di Zio
\texttt{0000-0002-9139-1451}
\end{minipage}

\vspace{1.0em}
{\small Submitted to \emph{AStA -- Advances in Statistical Analysis},
Statistical Methodology section}
\end{center}

\vspace{1.2em}
\noindent\textbf{Abstract}\quad
Constructing a probability distribution over a large discrete space of configurations, each defined by the joint states of several interacting variables, is a recurring problem when the available information consists of pairwise interaction strengths rather than observations of the configurations themselves. This is the situation in cross-impact scenario analysis, whose standard tool is deterministic: it identifies internally consistent configurations but attaches no probabilities to them and quantifies no uncertainty. We show that the interaction matrix is the canonical parameter of a discrete exponential family, a pairwise Markov random field over configurations, and we estimate it within a hierarchical Bayesian model from noisy ordinal ratings. The measurement layer is an ordered probit with rater-specific discrimination and error variance, extended to a finite mixture when raters disagree systematically. Posterior inference combines a blocked Gibbs sampler with data augmentation and exact enumeration of the configuration space, which is feasible at the sizes arising in practice, so that full posterior distributions are available for the probability and the rank of every configuration. We derive closed-form asymptotic standard errors for log-probabilities, show that the deterministic method is recovered as a zero-temperature limit, and formulate the selection of representative configurations as a submodular optimization problem with an approximation guarantee. Simulations show improved recovery and calibration over averaging the ratings, with the largest gains for heterogeneous panels.



\newpage

\section{Introduction}
\label{Introduction}
Estimating a probability distribution over a high-dimensional discrete space is
a standard problem when realizations of that space are observed. This paper
concerns a setting in which they are not. A system is described by $K$
categorical variables; interest lies in the joint distribution over the
$\prod_{k}m_k$ possible configurations of their states; and the only available
information is a collection of judgments, elicited from a panel of raters on an
ordinal scale, about how strongly each state of each variable promotes or
inhibits each state of every other. Not a single configuration is ever
observed, so the usual routes to fitting a discrete graphical model, maximum
likelihood or pseudo-likelihood from a sample of realizations
\citep{besag1974,besag1975}, do not apply.

Two features distinguish this inferential problem. First, what is elicited is
not the distribution but its potentials: raters report pairwise interaction
strengths, which places the data in the parameter space of an exponential family
rather than in its sample space. Second, the raters constitute a finite and
heterogeneous sample, so their reports are measurements carrying error, and the
structure of that error, how sharply a rater discriminates between impact
magnitudes, how noisily they respond, and whether distinct groups of raters hold
incompatible views, is itself an object of inference. Any adequate treatment
must therefore combine a model for the field with a model for the measurement
process that delivers it.

The problem arises in cross-impact analysis, a family of methods used to
construct scenarios from expert judgment in foresight, risk assessment and
policy planning \citep{gordon1968,helmer1981,godet2000}. Its dominant
systematic variant is Cross-Impact Balance (\CIB) analysis
\citep{weimer2006,weimer2023}, which decomposes a system into key variables
(\textit{descriptors}) and their mutually exclusive outcomes (\textit{states}).
An expert panel fills in a cross-impact matrix of ordinal judgments; the
algorithm then enumerates every configuration of the states, computes the net
systemic influence acting on each descriptor, and retains the self-consistent
configurations, those in which no descriptor faces pressure from the rest of
the system to move to a different state. The retained configurations are
reported as the scenarios of the study. Related approaches include
morphological analysis \citep{zwicky1969,ritchey2006}, fuzzy cognitive mapping
\citep{jetter2014} and disaggregative Delphi \citep{tapio2003}.

Despite this structural rigor, the method remains silent on critical inferential issues, such as quantifying the relative plausibility between consistent scenarios or determining if a different expert panel would produce the same results. \CIB\ cannot address these concerns because it fundamentally lacks a probability model. Indeed, without a likelihood function, the framework offers no statistical estimator, no standard error, and no capacity for formal hypothesis testing. The probabilistic branch of cross-impact analysis partially mitigates this issue; early efforts by \citet{gordon1968} and \citet{helmer1981} elicited conditional probabilities directly and adjusted them to ensure coherence, a strategy later mirrored by \citet{godet2000} in the development of \textsc{smic-prob}. More recently, \citet{roponen2023} translate probabilistic cross-impact statements into constraints on the joint scenario distribution and solve sequential optimization problems to recover it. While deriving explicit scenario probabilities constitutes a significant advance, these methods fall short of formal statistical inference. The resulting outputs function merely as point summaries of an optimization routine rather than proper parameter estimates of a statistical model. Furthermore, the framework treats the expert panel as a deterministic set of mathematical constraints rather than a sample, entirely ignoring elicitation error---such as systemic differences in expert reliability, scale interpretation, and response behavior.

This paper bridges the methodological gap by demonstrating that a cross-impact matrix formally represents the canonical parameter of a discrete exponential family. Recognizing this mathematical equivalence immediately unlocks the full standard statistical toolkit without introducing additional conceptual overhead. We synthesize this insight into a comprehensive methodology, termed Cross-Impact Random Fields (CIRF), offering the following primary contributions:

\begin{itemize}
    \item We define a pairwise Markov random field over the space of descriptor configurations $\X=\prod_k\{1,\dots,m_k\}$ whose energy is the sum of state plausibilities and pairwise cross-impacts, and whose Gibbs measure assigns a probability to every scenario (see Section~\ref{sec:framework}). The parameter is identified on an explicit canonical chart, and the measure is exactly computable by enumeration for the descriptor counts typical of applied foresight.
    \item We prove that the \CIB-consistent scenarios are precisely the local maxima of the field energy, and that the Gibbs measure converges to the uniform distribution on the global maximizers as the exploration temperature $\tau\to0$. \CIB\ is therefore recovered as the zero-temperature limit of CIRF. This is not merely a formal curiosity: it explains why \CIB\ sometimes returns a single scenario and sometimes dozens, and it turns the number of scenarios from an accident of the matrix into a tunable property of the measure.
    \item Ordinal cross-impact ratings are modeled by a hierarchical ordered probit with expert-specific discrimination $\lambda_e$ and error scale $\sigma_e$, optionally mixed over latent schools of thought (see Section~\ref{sec:method}). Experts become a sample, elicitation becomes measurement, and the posterior over the field propagates to every downstream quantity.
    \item We show that $\nabla_{\bth}\log\pi_{\bth,\tau}(x)=\tau^{-1}\{\bphi(x)-\bmu(\bth)\}$, where $\bmu(\bth)=\E_{\pi_{\bth,\tau}}[\bphi(X)]$, and use this identity to derive closed-form asymptotic standard errors for scenario log-plausibilities. The identity has a direct interpretation: the posterior variance of a scenario's log-plausibility is a quadratic form in the deviation of its feature vector from the field mean, so scenarios that are atypical of the field are the least precisely determined.
\item We formalize the selection of scenarios for downstream analysis as the maximization of a plausibility-weighted coverage functional. We prove this functional is monotone and submodular, ensuring that a greedy algorithm attains a $(1-1/e)$ approximation guarantee. Consequently, the proposed \kspan\ procedure replaces the arbitrary convention of reporting "three or four" scenarios with an auditable selection criterion and an explicit diminishing-returns curve.
\item A Monte Carlo study comprising $151$ posterior fits and $300$ simulated scenario landscapes demonstrates parameter recovery, calibration, and rank fidelity. The simulation quantifies the gains over plug-in estimation, which are largest under the conditions most typical of foresight panels: moderate panel sizes with heterogeneous and partially unreliable experts (Section~\ref{sec:results}). An illustrative example on European urban mobility in 2040 with a synthetic panel demonstrates the complete workflow.
\end{itemize}
\CIRF\ is a framework for reasoning coherently about expert judgments, not a device for predicting the future. The plausibility measure it returns is a calibrated summary of what a panel believes about the joint behavior of a system, with elicitation uncertainty propagated; it represents an epistemic state rather than a frequency, and it inherits the cognitive and selection biases present in the elicitation. Section~\ref{limit} states where the framework's guarantees end. The illustrative example in Section~\ref{sec:case} uses a synthetic panel generated from a documented ground truth, so that recovery can be checked against a known answer rather than asserted. For practitioners, the framework offers three things that current cross-impact practice lacks: scenario probabilities with credible intervals, an explicit model of differences between experts, and a principled rule for choosing which scenarios to report.

The remainder of the paper is organized as follows.
Section~\ref{sec:framework} develops the technical framework and its
relationship to existing cross-impact methods.
Section~\ref{sec:method} presents the measurement model, posterior computation,
asymptotic theory and decision layer. Section~\ref{sec:results} reports the
simulation study and the application. Section~\ref{sec:discussion} discusses
implications and limitations, and Section~\ref{sec:conclusions} concludes.
Proofs, full conditionals, the elicitation instrument and reproducibility details
are collected in the appendices.

\section{Technical framework}
\label{sec:framework}
Following standard practice in morphological and cross-impact analysis \citep{ritchey2006,weimer2006}, a system is described by $K$ descriptors (\textit{drivers, key uncertainties}) indexed by $k=1,\dots,K$. Descriptor $k$ takes one of $m_k\ge2$ mutually exclusive, collectively exhaustive states. A scenario is a complete assignment of one state to each descriptor, that is an element of the product space:
\begin{equation}
\X \;=\; \prod_{k=1}^{K}\{1,\dots,m_k\},
\qquad |\X| \;=\; \prod_{k=1}^{K} m_k .
\label{eq:space}
\end{equation}
The combinatorial size of $\X$ is the defining difficulty of the field: with $K=8$ descriptors of $3$ states each, $|\X|=6{,}561$, and with $K=15$ the space exceeds $14$ million. Scenario methods exist to reduce $\X$ to something a human
can reason about.
We encode a scenario by its sufficient statistic, the binary vector of first and second-order state indicators. 

\begin{equation}
\begin{split}
\bphi(x) \;&=\;
\Bigl(\,\underbrace{\1\{x_k=a\}}_{k,\,a}\;;\;
       \underbrace{\1\{x_k=a,\;x_l=b\}}_{k<l,\;a,\,b}\,\Bigr)
\;\in\;\{0,1\}^{D}, \\[1.5ex]
D &=\sum_k m_k+\sum_{k<l}m_km_l .
\end{split}
\label{eq:phi}
\end{equation}
Table~\ref{tab:notation} collects the notation used throughout.
\begin{table}[t]
\centering
\small
\caption{Notation.}
\label{tab:notation}
\begin{tabular}{ll}
\toprule
Symbol & Meaning \\
\midrule
$K$, $m_k$ & number of descriptors; number of states of descriptor $k$ \\
$\X$, $x$ & scenario space; a scenario (one state per descriptor) \\
$\bphi(x)$ & binary sufficient statistic of a scenario, Eq.~\eqref{eq:phi} \\
$\alpha_k(a)$ & prior plausibility of state $a$ of descriptor $k$ \\
$\beta_{kl}(a,b)$ & symmetric cross-impact between state $a$ of $k$ and $b$ of $l$ \\
$\bth=(\balpha,\bbeta)$ & canonical parameter of the field, $\bth\in\R^{D}$ \\
$U_{\bth}(x)$ & field energy (total impact score) of scenario $x$ \\
$\tau$ & exploration temperature \\
$\pi_{\bth,\tau}$ & Gibbs plausibility measure over $\X$ \\
$Z(\bth,\tau)$ & partition function \\
$\bmu(\bth)$ & mean parameter $\E_{\pi}[\bphi(X)]$ \\
$e=1,\dots,E$ & experts on the panel \\
$y_{ei}$ & ordinal rating of expert $e$ on elicitation item $i$ \\
$\lambda_e,\sigma_e$ & discrimination and error scale of expert $e$ \\
$g_{k\to l}(a,b)$ & directed latent cross-impact judgment \\
$H(\pi)$, $I(X_k;X_{-k})$ & entropy; coupling information of descriptor $k$ \\
$F(\Xs)$ & plausibility-weighted coverage of a scenario set $\Xs$ \\
\bottomrule
\end{tabular}
\end{table}

\subsection{The cross-impact random field}

A cross-impact random field on $\X$ is the pair $(U_{\bth},\tau)$ where the energy (equivalently, the total impact score) of a scenario is:
\begin{equation}
U_{\bth}(x)
\;=\;
\sum_{k=1}^{K}\alpha_k(x_k)
\;+\;
\sum_{1\le k<l\le K}\beta_{kl}(x_k,x_l)
\;=\;\bth^{\top}\bphi(x),
\label{eq:energy}
\end{equation}
and the induced plausibility measure is the Gibbs measure:
\begin{equation}
\pi_{\bth,\tau}(x)
\;=\;
\frac{\exp\{U_{\bth}(x)/\tau\}}{Z(\bth,\tau)},
\qquad
Z(\bth,\tau)=\sum_{x'\in\X}\exp\{U_{\bth}(x')/\tau\},
\qquad \tau>0 .
\label{eq:gibbs}
\end{equation}

The interpretation is deliberately close to existing practice, where the term
$\alpha_k(a)$ is the a priori plausibility that experts attach to state $a$
of descriptor $k$ in isolation; it plays the role of the marginal judgments
elicited in \textsc{smic-prob} \citep{godet2000}. The term $\beta_{kl}(a,b)$ is
the mutual promotion ($>0$) or inhibition ($<0$) between state $a$ of descriptor
$k$ and state $b$ of descriptor $l$; it is exactly the quantity that a \CIB\
cross-impact matrix records, and it is elicited on precisely the same ordinal
scale. What changes is the object these numbers define. In \CIB\ they define a
deterministic consistency test; in \CIRF\ they are the canonical parameters of a
discrete exponential family:
\begin{equation}
\pi_{\bth,\tau}(x)=\exp\bigl\{\tau^{-1}\bth^{\top}\bphi(x)-\log Z(\bth,\tau)\bigr\},
\label{eq:expfam}
\end{equation}
that is, a pairwise MRF of Potts type \citep{potts1952,besag1974}
with the maximum-entropy justification familiar from statistical mechanics
\citep{jaynes1957}: $\pi_{\bth,\tau}$ is the distribution of maximal entropy
subject to prescribed first- and second-order state frequencies
\citep{wainwright2008}.

The inclusion of the temperature parameter $\tau$ introduces a novel mechanism absent from conventional cross-impact frameworks. Functionally, this parameter rescales the energy landscape, thereby modulating how sharply the probability mass concentrates on the highest-energy configurations. It is
not separately identified from the overall scale of $\bth$, and we fix
$\tau=1$ for estimation (see Section~\ref{sec:method}); it is reintroduced afterwards
as an explicit exploration dial.
The parameterization in Eq.~\eqref{eq:energy} is redundant: adding a constant to
every $\alpha_k(\cdot)$, or adding a function of $a$ alone to
$\beta_{kl}(a,\cdot)$ while subtracting it from $\alpha_k(a)$, leaves
$\pi_{\bth,\tau}$ unchanged. We define the canonical chart:
\begin{equation}
\Theta_0=\Bigl\{\bth:\;\textstyle\sum_{a}\alpha_k(a)=0\;\forall k;\;\;
\sum_{a}\beta_{kl}(a,b)=0\;\forall b;\;\;
\sum_{b}\beta_{kl}(a,b)=0\;\forall a\Bigr\},
\label{eq:chart}
\end{equation}
of dimension $d_0=\sum_k(m_k-1)+\sum_{k<l}(m_k-1)(m_l-1)$; for $K=8$, $m_k=3$
this is $d_0=128$ against $D=276$ unconstrained.

For fixed $\tau>0$ the map $\bth\mapsto\pi_{\bth,\tau}$ restricted to $\Theta_0$
is injective, and every $\bth\in\R^{D}$ admits a unique
$\Pi_0(\bth)\in\Theta_0$ with $\pi_{\Pi_0(\bth),\tau}=\pi_{\bth,\tau}$, obtained
by double-centering each $\beta_{kl}$ and absorbing the removed row and column
effects into $\alpha_k$ and $\alpha_l$. All estimates reported in this paper are projected onto $\Theta_0$ before any
quantity is computed; the projection is verified numerically to leave the
plausibility measure invariant to machine precision
(proof in Appendix~\ref{app:ident}; numerical check in Appendix~\ref{app:repro}).

\subsection{Cross-impact balance as the zero-temperature limit}

We now make precise the relationship between \CIRF\ and \CIB. In \CIB\ analysis
the impact balance of descriptor $k$ in scenario $x$ is the vector of
scores that the remaining descriptors confer on each of its states,
\begin{equation}
\mathrm{IB}_k(a\,;x_{-k})
=\alpha_k(a)+\sum_{l\neq k}\beta_{kl}(a,x_l),
\qquad a=1,\dots,m_k,
\label{eq:ib}
\end{equation}
where $x$ is declared consistent if no descriptor is pushed away from its
assigned state, i.e.\ if $x_k\in\argmax_a \mathrm{IB}_k(a;x_{-k})$ for every $k$
\citep{weimer2006}.

Let $\mathcal{C}=\{x\in\X: x_k\in\argmax_a\mathrm{IB}_k(a;x_{-k})\ \forall k\}$
denote the \CIB-consistent set and
$\mathcal{M}=\argmax_{x\in\X}U_{\bth}(x)$ the global maximizers of the energy.
Then:
\begin{enumerate}[label=(\roman*),leftmargin=2em,itemsep=0.15em]
\item $\mathcal{C}$ is exactly the set of local maxima of $U_{\bth}$ under
single-descriptor moves, and $\mathcal{M}\subseteq\mathcal{C}$;
\item $\pi_{\bth,\tau}\to\mathrm{Unif}(\mathcal{M})$ as $\tau\downarrow0$, and
$\pi_{\bth,\tau}\to\mathrm{Unif}(\X)$ as $\tau\uparrow\infty$;
\item the zero-temperature Glauber dynamics of the field, i.e.\ iterated
single-site maximization of Eq.~\eqref{eq:ib}, has $\mathcal{C}$ as its set of
absorbing states; the sequential (one-descriptor-at-a-time) variant of \CIB\
succession is therefore greedy energy ascent on the field. The simultaneous
variant, which updates all inconsistent descriptors at once, is not guaranteed to
increase $U_{\bth}$ and can cycle.
\end{enumerate}
Proofs of (i)-(iii) are in Appendix~\ref{app:cib}.

As a result, we have three practical consequences. First, \CIB\ is not an
alternative to a probabilistic treatment but a degenerate case of one: it reports
the modes of $\pi_{\bth,\tau}$ and discards the measure. Second, the notorious
instability in the number of consistent scenarios, which can vary widely across
applications, is the well-understood phenomenon of a rugged
energy landscape, and is diagnosable through the entropy of $\pi_{\bth,\tau}$
rather than through trial and error on the matrix. Third, because
$\mathcal{M}\subseteq\mathcal{C}$ but not conversely, \CIB\ returns a set that
mixes global and merely local maxima with no way to tell them apart; \CIRF\
orders them by posterior plausibility and attaches credible intervals.

Let $H(\tau)=H(\pi_{\bth,\tau})$ be the Shannon entropy of the plausibility
measure. Then:
\begin{equation}
\frac{dH}{d\tau}=\frac{\Var_{\pi_{\bth,\tau}}\{U_{\bth}(X)\}}{\tau^{3}}\;\ge\;0,
\label{eq:dHdtau}
\end{equation}
so $H$ is non-decreasing in $\tau$, increasing strictly unless $U_{\bth}$ is
$\pi$-a.s.\ constant, with $H(0^+)=\log|\mathcal{M}|$ and
$H(\infty)=\log|\X|$ (Appendix~\ref{app:temp}).

Equation~\eqref{eq:dHdtau} converts the qualitative distinction between
``exploratory'' and ``consistency-focused'' scenario work into a single
continuous parameter, and the variance of the energy---the heat capacity of the
field---measures how responsive the scenario set is to that choice. For $\bth\in\Theta_0$, the descriptors are mutually independent under
$\pi_{\bth,\tau}$ if and only if $\beta_{kl}\equiv0$ for all $k<l$. Equivalently,
the total correlation $\mathrm{TC}(\pi)=\sum_k H(X_k)-H(X)$ vanishes exactly when
all cross-impacts vanish (Appendix~\ref{app:indep}). This provides the natural null model against which a
cross-impact study should be judged: if $\mathrm{TC}(\pi)\approx0$ the elicitation
has found no systemic structure, and the exercise reduces to independent
descriptor forecasting.

\subsection{The scenario information identity}

The final structural finding ensures the tractability of uncertainty quantification. Because Eq.~\eqref{eq:expfam} characterizes an exponential family, the gradient of a scenario's log-plausibility admits a closed-form expression. Let $\bmu(\bth)=\E_{\pi_{\bth,\tau}}[\bphi(X)]$ denote the mean parameter. Then
for every $x\in\X$,
\begin{equation}
\nabla_{\bth}\log\pi_{\bth,\tau}(x)
=\frac{\bphi(x)-\bmu(\bth)}{\tau},
\qquad
\nabla^2_{\bth}\log Z=\frac{\Cov_{\pi_{\bth,\tau}}\{\bphi(X)\}}{\tau^{2}} .
\label{eq:identity}
\end{equation}
The identity follows from the cumulant structure of exponential families
(Appendix~\ref{app:identity}).

The substantive interpretation of Eq.~\eqref{eq:identity} warrants explicit articulation. The sensitivity of a scenario's log-plausibility to the field parameters is governed by $\bphi(x)-\bmu$, the deviation of the scenario's descriptor states and state pairs from the mean behavior of the field. Typical scenarios, characterized by feature vectors near the field average, exhibit log-plausibilities robust to elicitation error. Conversely, extreme scenarios, often the configurations of greatest interest in foresight exercises, tend to be the most sensitive to the underlying data. Section~\ref{sec:method} translates this identity into standard errors, while Section~\ref{sec:results} demonstrates the near-exactness of the resulting approximation.
Table~\ref{tab:compare} contextualizes \CIRF\ within the broader methodological landscape. This comparison intentionally concedes the primary advantage of classical methods: the intuitive transparency of a manually populated cross-impact matrix. Furthermore, the proposed framework inherits, rather than resolves, the substantial elicitation burden characteristic of \CIB. In both approaches, the required number of pairwise judgments scales quadratically as $O(K^2m^2)$.
\begin{table}[t]
\centering
\caption{Cross-impact and scenario construction methods. ``Panel UQ'' denotes
quantification of the uncertainty induced by a finite expert panel;
``heterog.'' whether experts are allowed to differ systematically.}
\label{tab:compare}
\resizebox{\textwidth}{!}{%
\begin{tabular}{lccccc}
\toprule
 & Scenario & Likelihood & Panel & Expert & Set \\
Method & probs. & / estimator & UQ & heterog. & selection \\
\midrule
Morphological analysis \citep{ritchey2006}     & no  & no  & no  & no  & manual \\
\textsc{smic-prob} \citep{godet2000}           & yes & no  & no  & no  & manual \\
CIB \citep{weimer2006}                         & no  & no  & no  & no  & consistent set \\
\textsc{exit} \citep{panula2018}               & no  & no  & no  & no  & n/a \\
Fuzzy cognitive maps \citep{jetter2014}        & no  & no  & no  & partial & manual \\
Probabilistic \textsc{cia} \citep{roponen2023} & yes & no  & no  & no  & manual \\
\textbf{CIRF (this paper)}                     & yes & yes & yes & yes & $k$-SPAN \\
\bottomrule
\end{tabular}%
}
\end{table}

\section{Methodology}
\label{sec:method}

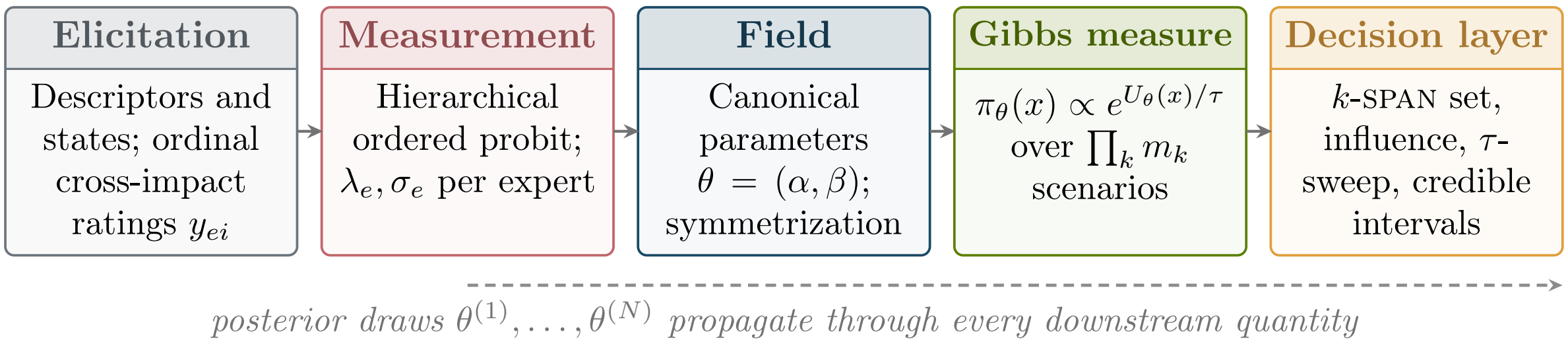
\begin{figure}[t]
\centering

\newlength{\cirfgap}\setlength{\cirfgap}{0.26cm}    
\newlength{\cirfpad}\setlength{\cirfpad}{0.13cm}    
\newlength{\cirfvpad}\setlength{\cirfvpad}{0.13cm}  
\newlength{\cirfsep}\setlength{\cirfsep}{0.14cm}    
\newlength{\cirfbox}\newlength{\cirftxt}\newlength{\cirfstep}

\setlength{\cirfbox}{\dimexpr(\linewidth-4\cirfgap)/5\relax}
\setlength{\cirftxt}{\dimexpr\cirfbox-2\cirfpad\relax}
\setlength{\cirfstep}{\dimexpr\cirfbox+\cirfgap\relax}

\providecommand{\cirftitle}[1]{\adjustbox{max width=\cirftxt}{#1}}

\pgfdeclarelayer{cirfbg}
\pgfsetlayers{cirfbg,main}

\begin{tikzpicture}[
    title/.style={
        anchor=north, inner sep=0pt, text width=\cirftxt, align=center,
        font=\small\bfseries\linespread{1}\selectfont
    },
    body/.style={
        anchor=north, inner sep=0pt, text width=\cirftxt, align=center,
        font=\footnotesize\linespread{1}\selectfont
    },
    flow/.style={-{Stealth[length=4.5pt,width=4pt]},
                 draw=black!55, line width=0.8pt}
]

\coordinate (Bcap) at (0,0);
\node[title, text=cirfA!75!black] (t1) at (0,-\cirfvpad)               {\cirftitle{Elicitation}};
\node[title, text=cirfB!75!black] (t2) at ([xshift=\cirfstep]t1.north) {\cirftitle{Measurement}};
\node[title, text=cirfC!75!black] (t3) at ([xshift=\cirfstep]t2.north) {\cirftitle{Field}};
\node[title, text=cirfD!75!black] (t4) at ([xshift=\cirfstep]t3.north) {\cirftitle{Gibbs measure}};
\node[title, text=cirfE!75!black] (t5) at ([xshift=\cirfstep]t4.north) {\cirftitle{Decision layer}};

\node[fit=(t1)(t2)(t3)(t4)(t5), inner sep=0pt, draw=none] (tspan) {};
\coordinate (Btop)  at ([yshift=-\cirfvpad]tspan.south);
\coordinate (Bbody) at ([yshift=-\cirfsep]Btop);

\node[body] (b1) at (t1.north |- Bbody)
     {Descriptors and states; ordinal cross-impact ratings $y_{ei}$};
\node[body] (b2) at (t2.north |- Bbody)
     {Hierarchical ordered probit; $\lambda_e,\sigma_e$ per expert};
\node[body] (b3) at (t3.north |- Bbody)
     {Canonical parameters $\theta=(\alpha,\beta)$; symmetrization};
\node[body] (b4) at (t4.north |- Bbody)
     {$\pi_{\theta}(x)\propto e^{U_{\theta}(x)/\tau}$ over $\prod_k m_k$ scenarios};
\node[body] (b5) at (t5.north |- Bbody)
     {$k$-\textsc{span} set, influence, $\tau$-sweep, credible intervals};

\node[fit=(b1)(b2)(b3)(b4)(b5), inner sep=0pt, draw=none] (bspan) {};
\coordinate (Bfoot) at ([yshift=-\cirfvpad]bspan.south);

\foreach \n/\c in {t1/cirfA, t2/cirfB, t3/cirfC, t4/cirfD, t5/cirfE}{%
  \coordinate (L) at ($(\n.north west)-(\cirfpad,0)$);
  \coordinate (R) at ($(\n.north east)+(\cirfpad,0)$);
  \begin{pgfonlayer}{cirfbg}
    \fill[\c!4, rounded corners=2.5pt] (L |- Bcap) rectangle (R |- Bfoot);
    \begin{scope}
      \clip[rounded corners=2.5pt] (L |- Bcap) rectangle (R |- Bfoot);
      \fill[\c!16] (L |- Bcap) rectangle (R |- Btop);
    \end{scope}
    \draw[\c, line width=0.6pt] (L |- Btop) -- (R |- Btop);
    \draw[\c, line width=0.7pt, rounded corners=2.5pt]
          (L |- Bcap) rectangle (R |- Bfoot);
  \end{pgfonlayer}
}

\foreach \n in {t1,t2,t3,t4}{%
  \coordinate (E) at ($(\n.north east)+(\cirfpad,0)$);
  \coordinate (M) at ($(E |- Bcap)!0.5!(E |- Bfoot)$);
  \draw[flow] (M) -- ($(M)+(\cirfgap,0)$);
}

\coordinate (Dash)  at ([yshift=-0.30cm]Bfoot);
\coordinate (DashL) at (t2.north |- Dash);
\coordinate (DashR) at ($(t5.north east)+(\cirfpad,0)$);
\draw[-{Stealth[length=4pt,width=3.5pt]}, draw=black!45, line width=0.9pt,
      dash pattern=on 3pt off 2pt] (DashL) -- (DashR |- Dash);
\coordinate (Mid) at ($(t1.north)!0.5!(t5.north)$);
\node[anchor=north, inner sep=0pt, text=black!55,
      font=\footnotesize\itshape\linespread{1}\selectfont]
      at ([yshift=-0.14cm]Mid |- Dash)
      {posterior draws $\theta^{(1)},\dots,\theta^{(N)}$ propagate through
       every downstream quantity};

\end{tikzpicture}

\caption{The \CIRF\ pipeline. Ordinal elicitation feeds a hierarchical
measurement model; the resulting canonical parameters define a Gibbs measure
over the whole scenario space; posterior draws propagate to every downstream
quantity, so that scenario rankings, influence diagnostics and the selected
scenario set all carry credible intervals.}
\label{fig:framework}
\end{figure}

Section~\ref{sec:framework} treated the field parameters as fixed quantities. In applied settings, however, researchers must estimate these parameters from the imperfect elicitations of a finite panel. Consequently, this section establishes the measurement model linking ordinal judgments to $\bth$, derives the posterior computation alongside its asymptotic properties, and formulates the decision layer that operates on the fitted measure. Figure~\ref{fig:framework} provides a visual summary of this workflow.
\smallskip

\subsection{Elicitation design and hierarchical model}

Each expert $e=1,\dots,E$ evaluates two blocks of items using a symmetric ordinal scale of $S$ categories. In alignment with standard \CIB\ practice, we set $S=7$, ranging from $-3$ (\textit{strongly inhibits}) to $+3$ \textit{(strongly promotes}). The first block requires experts to rate the independent plausibility of each state $a$ for every descriptor $k$. This generates $\sum_k m_k$ items and determines the parameter $\alpha_k(a)$. The second block requires experts to assess the conditional impact between distinct descriptors: if descriptor $k$ takes state $a$, how does this influence the probability of descriptor $l$ adopting state $b$? This second block produces $\sum_{k\neq l}m_km_l$ items and defines the directed latent judgment $g_{k\to l}(a,b)$. Let $i=1,\dots,I$ index all items, and define $\bm{g}\in\R^{I}$ as the vector of corresponding latent judgments. For instance, a system with $K=8$ descriptors and $3$ states per descriptor yields $I=24+504=528$ items. The framework seamlessly accommodates item non-response via an indicator mask $r_{ei}\in\{0,1\}$. Furthermore, it natively supports partial designs, where experts rate only specific subsets of descriptor pairs, offering a practical strategy to manage cognitive burden when $K$ grows large.

The application of ordinal scales inherently introduces systematic expert heterogeneity. Responses vary widely, with some experts sharply discriminating between impact magnitudes while others compress their evaluations toward the neutral category or respond with substantial noise. Using the panel mean of raw scores as the cross-impact matrix, as standard practice does, ignores this heterogeneity. We address this limitation through explicit statistical modeling. Let $z_{ei}$ represent the latent continuous judgment that drives the response of expert $e$ to item $i$:
\begin{align}
z_{ei} \mid \bm{g},\lambda_e,\sigma_e
&\;\sim\; \mathcal{N}\bigl(\lambda_e\,g_i,\;\sigma_e^2\bigr), \label{eq:latent}\\[2pt]
y_{ei} &\;=\; s \quad\Longleftrightarrow\quad c_{s-1} < z_{ei} \le c_{s},
\qquad s=1,\dots,S, \label{eq:cuts}
\end{align}
with fixed, equally spaced cut-points
$-\infty=c_0<c_1<\dots<c_{S-1}<c_S=\infty$, $c_s=s-\tfrac{S}{2}$ for
$s=1,\dots,S-1$, which pin the location and unit of the latent scale to the
elicitation instrument itself. Cut-points are common to all experts; individual
response styles are captured through $\lambda_e$ and $\sigma_e$ rather than
through expert-specific thresholds. The
parameter $\lambda_e>0$ is expert $e$'s discrimination: a large
$\lambda_e$ means this expert's ratings track the panel-level judgment with
strong contrast, a small one that the expert compresses toward the neutral
category. The parameter $\sigma_e$ is the expert's error scale; the ratio
$\lambda_e/\sigma_e$ is the familiar signal-to-noise or reliability index of
psychometrics. The common scale indeterminacy of $(\lambda_e,\bm{g})$ is removed
by the constraint:
\begin{equation}
\prod_{e=1}^{E}\lambda_e = 1 ,
\label{eq:lamconstraint}
\end{equation}
which we impose by rescaling after each sweep of the sampler (see below). The priors are:
\begin{equation}
\begin{split}
g_i \mid s^2 &\iid \mathcal{N}(0,s^2),\qquad
\lambda_e \iid \mathcal{N}_{+}(1,0.5^2),\\[1.5ex]
\sigma_e^{2} &\iid \mathrm{Inv\text{-}Gamma}(3,2),\qquad
s^{2} \sim\mathrm{Inv\text{-}Gamma}(2,2),
\end{split}
\label{eq:priors}
\end{equation}
where $\mathcal{N}_+$ denotes the normal truncated to $(0,\infty)$. The
hierarchical prior on $\bm{g}$ shrinks weakly supported cells of the cross-impact
matrix toward zero, which matters because the matrix is large relative to $E$ and
most applied matrices are sparse; a horseshoe or spike-and-slab prior may be
substituted when stronger sparsity is desired, at the cost of conjugacy.

\subsection{From directed judgments to a symmetric field}

Elicited cross-impacts are directed: experts are asked what $k$ does to
$l$, and separately what $l$ does to $k$. A Gibbs measure, by contrast, requires
a symmetric potential. We define:
\begin{equation}
\beta_{kl}(a,b)\;=\;\tfrac12\bigl\{g_{k\to l}(a,b)+g_{l\to k}(b,a)\bigr\},
\label{eq:symm}
\end{equation}
and retain the discarded antisymmetric part as a diagnostic rather than
discarding it silently:
\begin{equation}
A_{kl}\;=\;\frac{\bigl\|G_{k\to l}-G_{l\to k}^{\top}\bigr\|_F}
                {\|G_{k\to l}\|_F+\|G_{l\to k}\|_F}\;\in\;[0,1],
\label{eq:asym}
\end{equation}
where $G_{k\to l}$ is the $m_k\times m_l$ matrix of directed judgments. The quantity $A_{kl}$ affords two distinct analytical readings. A low value signifies that the panel evaluates the relationship as a mutual association, which the underlying field accurately models. A high value indicates a directional asymmetry in the panel's judgments: $k$ is judged to influence $l$ much more strongly than the reverse. Because the symmetric field cannot express direction, large values of $A_{kl}$ identify the pairs for which the equilibrium reading of the model is weakest. To address this limitation, Section~\ref{sec:conclusions} formulates a non-reversible dynamic extension that directly utilizes the antisymmetric part.

Conditional on the cut-points, Eqs.~\eqref{eq:latent}-\eqref{eq:priors} form a
conditionally conjugate hierarchy, and we sample the posterior by a blocked Gibbs
sampler with Albert-Chib data augmentation \citep{albert1993}. One sweep
comprises: (i) truncated-normal draws of all latent $z_{ei}$; (ii) a conjugate
normal draw of $\bm{g}$; (iii) truncated normal draws of $\lambda_e$;
(iv) inverse-gamma draws of $\sigma_e^2$; (v) an inverse-gamma draw of $s^2$;
(vi) rescaling to enforce Eq.~\eqref{eq:lamconstraint}. Full conditionals are
given in Appendix~\ref{app:sampler}. The rescaling leaves the likelihood invariant but not
the priors, so it is not an exact Markov transition for the unconstrained
posterior; an exact alternative runs the sampler without step (vi) and normalizes
the stored draws. In a check on ten replicate panels ($E=20$) the two versions gave
Kullback--Leibler divergences from the truth differing by at most $0.0006$ nats and
coverages of $0.939$ and $0.941$ (Appendix~\ref{app:repro}). Every step is vectorized over experts and
items, so the cost of a sweep is $O(EI)$ and is independent of $|\X|$: the
measurement model does not know how large the scenario space is.

Each retained draw $\bm{g}^{(t)}$ is mapped through Eqs.~\eqref{eq:symm} and the
canonical projection to a field
$\bth^{(t)}\in\Theta_0$, and thence to a complete plausibility measure
$\pi^{(t)}=\pi_{\bth^{(t)},\tau}$ over all of $\X$. To maintain rigorous uncertainty quantification, the algorithm computes every downstream metric---including scenario probabilities, ranks, entropies, coupling information, and selected scenario sets---independently for each posterior draw. This procedure yields full posterior distributions rather than isolated point estimates, representing the primary operational advantage of formalizing cross-impact analysis within a strict likelihood framework.

\subsection{Asymptotics and closed-form standard errors}

Because experts are modeled as a sample from a rater population, the asymptotic theory is that of standard parametric M-estimation rather than that of
spatial random fields: the field itself is a deterministic transformation of
$\bm{g}$, not a source of dependence across observations. Regularity conditions and proofs of
Eqs.~\eqref{eq:bvm}--\eqref{eq:delta} are in Appendix~\ref{app:bvm}.

Let $\hat{\bm{g}}$ denote the maximizer of the marginal likelihood, with
$\lambda_e$ and $\sigma_e$ integrated out as random effects. As $E\to\infty$ with
$I$ fixed, the posterior of $\bm{g}$ contracts at rate $E^{-1/2}$ and
\begin{equation}
\sqrt{E}\,\bigl(\bm{g}-\hat{\bm{g}}\bigr)\;\big|\;\mathbf{y}
\;\dto\;\mathcal{N}\bigl(\bm{0},\,\mathcal{I}^{-1}\bigr)
\quad\text{in probability},
\label{eq:bvm}
\end{equation}
where $\mathcal{I}$ is the Fisher information of a single rater's response vector.
Consequently $\sqrt{E}(\bth-\hat{\bth})\mid\mathbf{y}\dto
\mathcal{N}(\bm{0},\bm{V})$ with $\bm{V}=J\mathcal{I}^{-1}J^{\top}$ and $J$ the
Jacobian of the linear map $\bm{g}\mapsto\bth$ defined by the symmetrization
\eqref{eq:symm} followed by the projection $\Pi_0$. For any scenario $x\in\X$:
\begin{equation}
\sqrt{E}\,\Bigl\{\log\pi_{\bth,\tau}(x)-\log\pi_{\hat\bth,\tau}(x)\Bigr\}
\;\dto\;
\mathcal{N}\!\left(0,\;
\frac{\{\bphi(x)-\bmu\}^{\top}\bm{V}\{\bphi(x)-\bmu\}}{\tau^{2}}\right),
\label{eq:delta}
\end{equation}
so that an approximate posterior standard deviation for a scenario's
log-plausibility is:
\begin{equation}
\widehat{\mathrm{sd}}\bigl\{\log\pi(x)\bigr\}
=\frac{1}{\tau}\sqrt{\{\bphi(x)-\hat\bmu\}^{\top}\,
\widehat{\bSigma}_{\bth}\,\{\bphi(x)-\hat\bmu\}},
\label{eq:deltasd}
\end{equation}
where $\widehat{\bSigma}_{\bth}$ is the posterior covariance of the canonical
parameters (an estimate of $\bm{V}/E$), requiring no further sampling.

This formulation requires only one quadratic form per scenario and makes the source of scenario-level uncertainty explicit: the variance is the squared norm of the deviation $\bphi(x)-\hat\bmu$ in the metric defined by the posterior covariance $\widehat{\bSigma}_{\bth}$ (\textit{this is not a Mahalanobis distance, which would use the inverse covariance}). Section~\ref{sec:sim} validates this approximation against the full posterior distribution.

The normalized entropy
$\bar H=H(\pi)/\log|\X|$ measures how far the elicitation has narrowed the space
of futures, from $0$ (a single scenario) to $1$ (no information). The total
correlation $\mathrm{TC}(\pi)$ measures how much
of that narrowing is due to systemic interaction rather than to marginal judgments. The number $n_{90}=\min\{n:\sum_{j\le n}\pi_{(j)}\ge0.9\}$ of
scenarios needed to cover $90\%$ of plausibility mass gives a direct, auditable
answer to ``\textit{how many scenarios does this system have?}''.

The systemic importance of descriptor $k$ is quantified by its coupling
information:
\begin{equation}
I(X_k;X_{-k})=H(X_k)+H(X_{-k})-H(X),
\label{eq:coupling}
\end{equation}
the mutual information between a descriptor and the rest of the system under
$\pi$. Because $I(X_k;X_{-k})\le H(X_k)$, we also report the scale-free lock-in ratio:
\begin{equation}
L_k=\frac{I(X_k;X_{-k})}{H(X_k)}\in[0,1],
\label{eq:lock}
\end{equation}
defined whenever $H(X_k)>0$, which equals $1$ when descriptor $k$ is a
deterministic function of the others and $0$ when it is independent of them. Unlike the row-sum ``activity'' scores of
classical cross-impact analysis, Eqs.~\eqref{eq:coupling}-\eqref{eq:lock} are
properties of the induced measure rather than of the raw matrix, and they inherit
credible intervals from the posterior. A descriptor with low $L_k$ is a degree of freedom of the fitted
system: the place where policy or strategy has room to
act, and, as Section~\ref{sec:case} shows, often the place where experts disagree.

Foresight practice reports a handful of scenarios. Which handful is usually decided by discussion; we formalize the choice. Let
$\mathrm{sim}(x,x')=1-K^{-1}\sum_k\1\{x_k\neq x'_k\}$ be the normalized agreement
between two scenarios, and define the plausibility-weighted coverage of a
set $\Xs\subset\X$,
\begin{equation}
F(\Xs)\;=\;\sum_{x\in\X}\pi(x)\,\max_{s\in\Xs}\,\mathrm{sim}(x,s),
\label{eq:coverage}
\end{equation}
which is the expected similarity between a scenario drawn from the fitted
plausibility measure and its closest representative in the reported set: a
scenario set is good to the extent that a randomly realized future would be well
described by one of its members. $F$ is non-negative, monotone and submodular on $2^{\X}$. Consequently the greedy
algorithm that starts from $\Xs_0=\emptyset$ and repeatedly adds
$\argmax_{s}F(\Xs_{j}\cup\{s\})$ returns a set $\Xs_k$ with
$F(\Xs_k)\ge(1-1/e)\max_{|\Xs|=k}F(\Xs)$ \citep{nemhauser1978}; the proof is
in Appendix~\ref{app:submod}. For computational convenience we restrict the candidates to
the $600$ most plausible scenarios, while $F$ is always evaluated over all of $\X$;
the guarantee then holds relative to the best $k$-subset of that candidate pool.

We call this procedure \kspan. Its practical value is not only the guarantee but
the diminishing-returns curve $k\mapsto F(\Xs_k)$, which turns ``\textit{how many
scenarios should we report?}'' into an empirical question with a visible answer.
Determinantal point processes \citep{kulesza2012} offer an alternative
diversity criterion; we prefer Eq.~\eqref{eq:coverage} because its units are
interpretable and because $F(\X)=1$ provides a natural normalization.

Because each posterior draw induces a complete ranking of $\X$, we report for
each scenario the posterior probability that it belongs to the $n$ most
plausible, $P(x\in\text{top-}n\mid\mathbf{y})$. This is the quantity a user
actually needs when deciding whether a scenario is robustly important or an
artifact of a particular elicitation round.

\subsection{Latent schools of thought}
\label{sec:mixture}

As previously stated, computing the simple average of a divergent expert panel yields a consensus model that fails to reflect any individual member's true assessment. To address this structural flaw, we specify the latent judgments as a finite mixture: let
$w_e\in\{1,\dots,G\}$ be expert $e$'s unobserved group with
$\Prob(w_e=h)=\rho_h$, and replace $\bm{g}$ in Eq.~\eqref{eq:latent} by
$\bm{g}^{(w_e)}$, with independent priors on each $\bm{g}^{(h)}$. We use equal
mixing weights, $\rho_h=1/G$, and fix $G=2$ in the example; a Dirichlet prior on
$\bm\rho$ and formal selection of $G$ are straightforward extensions. Label
switching is resolved by anchoring one expert to the first group. Each
group then induces its own plausibility measure $\pi^{(h)}$, and the divergence
between groups is summarized by the Jensen-Shannon divergence:
\begin{equation}
\mathrm{JS}\bigl(\pi^{(1)},\pi^{(2)}\bigr)
=\tfrac12\KL\bigl(\pi^{(1)}\,\|\,\bar\pi\bigr)
+\tfrac12\KL\bigl(\pi^{(2)}\,\|\,\bar\pi\bigr),
\qquad \bar\pi=\tfrac12(\pi^{(1)}+\pi^{(2)}),
\label{eq:js}
\end{equation}
which is bounded by $\log2$ and has the interpretation of the information gained
about which school a randomly drawn future ``belongs to''. Unlike
consensus-measurement statistics computed on the raw ratings, Eq.~\eqref{eq:js}
measures disagreement in the space of futures: two panels can differ
sharply on individual matrix cells while implying nearly identical scenario
landscapes, and conversely.

\subsection{Computation}

All quantities above require $Z(\bth,\tau)$ and expectations under $\pi$. For
$|\X|$ up to roughly $10^6$, which covers $K\le12$ descriptors with three
states and hence many published cross-impact studies, these
are computed exactly by enumeration, at cost $O(|\X|D)$ per draw using a
precomputed design matrix; the case study of Section~\ref{sec:case}
($|\X|=6{,}561$, $1{,}000$ draws) runs in under a minute on one CPU core. Beyond
that range, three standard routes apply without altering the framework:
maximum pseudo-likelihood \citep{besag1975} or contrastive divergence
\citep{hinton2002} for point estimation, neither of which requires $Z$; annealed
importance sampling \citep{neal2001} for $Z$ itself; and Gibbs sampling on $\X$
\citep{geman1984} for the decision-layer quantities, all of which are
expectations under $\pi$. We note
that the exactness available in the applied regime is a genuine advantage of
working with discrete descriptors: the intractability that usually attends Markov
random fields does not bind at foresight scale.

\section{Results}
\label{sec:results}

\subsection{Simulation study}
\label{sec:sim}

We generate synthetic panels from the model of Section~\ref{sec:method} with
$K=6$ descriptors of $m=3$ states, so that $|\X|=729$ and all quantities are
computed exactly. Ground-truth judgments are drawn as
$g_i\sim\mathcal{N}(0,1.1^2)$ for cross-impact items, of which a fraction $0.45$
is set to zero to mimic the sparsity of applied matrices, and
$g_i\sim\mathcal{N}(0,0.5^2)$ for plausibility items. Expert discriminations are
log-normal with log-scale standard deviation $0.35$, normalized to unit geometric
mean, error variances are drawn from the $\mathrm{Inv\text{-}Gamma}(3,2)$ prior of
Eq.~\eqref{eq:priors}, $5\%$ of items
are missing at random, and ordinal responses are generated through
Eqs.~\eqref{eq:latent}-\eqref{eq:cuts}. Panel size varies over
$E\in\{5,10,20,40,80\}$ with $R=100$ replicates per cell; each replicate is fitted
with $1{,}000$ Gibbs sweeps ($400$ discarded, thinned by $2$). We compare three
estimators of the plausibility measure:

\begin{itemize}
    \item \CIRF: the posterior mean field of Section~\ref{sec:method}.
\item Plug-in: the item-wise mean of raw ordinal scores, symmetrized and projected onto $\Theta_0$. This is the estimator implicit in standard \CIB\ and
cross-impact practice. To avoid an unfair comparison arising purely from scale,
we grant it an oracle rescaling: the scalar $c>0$ minimizing
$\KL(\pi^{\star}\|\pi_{c\hat\bth})$ against the true measure, a quantity no
analyst could compute.
\item Independence: the plug-in model with all cross-impacts set to zero,
likewise oracle-rescaled; this is the null model of Section~\ref{sec:framework}.
\end{itemize}

Performance is measured by $\KL(\pi^{\star}\|\hat\pi)$ over the full scenario
space, by RMSE in the canonical parameters, by Kendall's $\tau$ between true and
estimated log-plausibility over the $100$ most plausible scenarios, and by the
empirical coverage of $95\%$ credible intervals for $\log\pi(x)$ at $60$
scenarios drawn at random per replicate. Section~\ref{sec:ablation} repeats the
design with a heterogeneous rater population---discrimination dispersion raised
from $0.35$ to $0.75$ on the log scale, error scales drawn from a
heavier-tailed inverse gamma and $10\%$ missingness---to emulate a foresight
panel containing both domain specialists and generalists.

\begin{figure}[t]
\centering
\includegraphics[width=\textwidth]{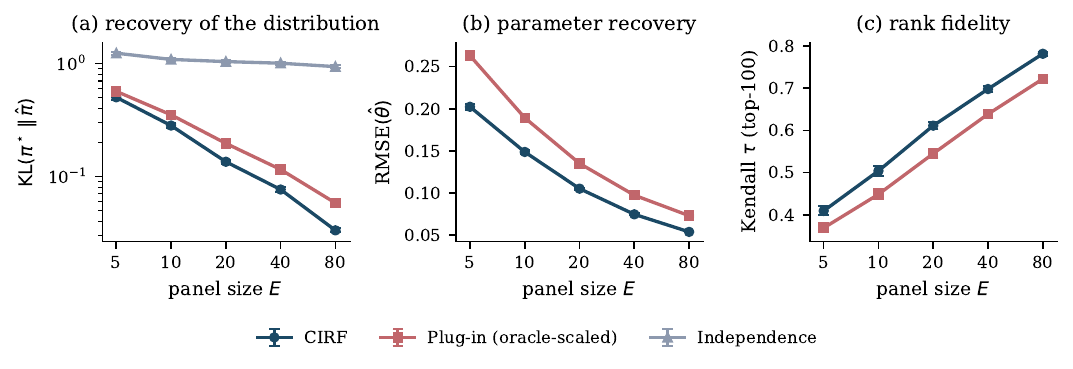}
\caption{Recovery as a function of panel size ($R=100$ replicates per point,
error bars are Monte Carlo standard errors). (a) Divergence from the true
plausibility measure; the independence model does not improve with $E$.
(b) RMSE in the canonical parameters. (c) Rank fidelity over the $100$ most
plausible scenarios.}
\label{fig:recovery}
\end{figure}

Table~\ref{tab:sim} and Figure~\ref{fig:recovery} report the main results.
\CIRF\ dominates both baselines at every panel size. Divergence from the true
plausibility measure falls from $0.503$ nats at $E=5$ to $0.033$ at $E=80$,
approximately as $E^{-1}$, while the oracle-rescaled plug-in falls only to
$0.058$; the relative improvement widens with panel size, from $11\%$ at
$E=5$ to $43\%$ at $E=80$. The reason is instructive: under the data-generating model the plug-in estimator
is not merely noisier but inconsistent. The expected ordinal response is a
nonlinear, saturating function of the latent judgment, because of rounding and
the bounded scale, averaged over the distribution of $\lambda_e$ and $\sigma_e$.
Its departure from linearity differs across items, so no single rescaling, not
even the oracle one, removes it, and adding experts does not either. The independence model stalls near $1$ nat regardless of $E$,
confirming that in a system with genuine cross-impacts the interaction structure,
not the marginals, carries the information.

\begin{table}[t]
\centering
\small
\caption{Simulation results, $K=6$, $|\X|=729$, $R=100$ replicates per cell.
Columns 2--4 report $\KL(\pi^{\star}\|\hat\pi)$ in nats; ``gain'' is the
reduction achieved by \CIRF\ relative to the oracle-rescaled plug-in. Columns
6--7 report RMSE in the canonical parameters, columns 8--9 Kendall's rank
correlation over the $100$ most plausible scenarios, and the last two columns
the empirical coverage and mean width of nominal $95\%$ credible intervals for
$\log\pi(x)$. Monte Carlo standard errors are at most $0.027$ for the \CIRF\
divergences and $0.006$ for coverage.}
\label{tab:sim}
\begin{tabular}{rrrrcrrrrrr}
\toprule
 & \multicolumn{3}{c}{$\KL(\pi^{\star}\|\hat\pi)$} &  & \multicolumn{2}{c}{RMSE$(\hat\bth)$} & \multicolumn{2}{c}{Kendall $\tau$} & \multicolumn{2}{c}{95\% CrI} \\
\cmidrule(lr){2-4}\cmidrule(lr){6-7}\cmidrule(lr){8-9}\cmidrule(lr){10-11}
$E$ & \CIRF & Plug-in & Indep. & gain & \CIRF & Plug-in & \CIRF & Plug-in & cov. & width \\
\midrule
5 & 0.503 & 0.568 & 1.238 & 11\% & 0.202 & 0.263 & 0.409 & 0.369 & 0.945 & 4.77 \\
10 & 0.282 & 0.351 & 1.090 & 20\% & 0.149 & 0.189 & 0.504 & 0.449 & 0.942 & 3.41 \\
20 & 0.135 & 0.196 & 1.043 & 31\% & 0.105 & 0.135 & 0.611 & 0.545 & 0.952 & 2.49 \\
40 & 0.076 & 0.115 & 1.009 & 34\% & 0.075 & 0.097 & 0.698 & 0.639 & 0.942 & 1.75 \\
80 & 0.033 & 0.058 & 0.941 & 43\% & 0.054 & 0.073 & 0.782 & 0.722 & 0.938 & 1.25 \\
\bottomrule
\end{tabular}

\end{table}

Rank fidelity (Figure~\ref{fig:recovery}c) deserves separate comment because it
is the quantity foresight users care about most: Kendall's $\tau$ over the top
$100$ scenarios rises from $0.409$ to $0.782$, and even at $E=80$ it is far from
unity. This is not a defect of the estimator but a property of the problem: the
plausibility landscape spans many orders of magnitude and its tail ranks are
genuinely weakly determined by a panel of any realistic size. A method that
reported a single confident ranking of thousands of scenarios would be
misrepresenting the evidence, which is precisely the argument for reporting
$P(x\in\text{top-}n)$ rather than a point ranking.

\begin{figure}[t]
\centering
\includegraphics[width=0.74\textwidth]{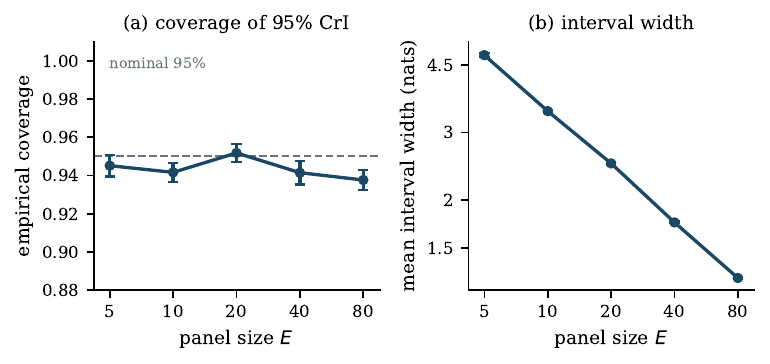}
\caption{Calibration. (a) Empirical coverage of nominal $95\%$ credible intervals
for scenario log-plausibilities (dashed line: nominal level). (b) Mean interval
width, contracting at the $E^{-1/2}$ rate}
\label{fig:calibration}
\end{figure}

Empirical coverage of nominal $95\%$ credible intervals for $\log\pi(x)$ ranges
between $0.938$ and $0.952$ (Table~\ref{tab:sim}, Figure~\ref{fig:calibration}a),
with no value further than two Monte Carlo standard errors from the nominal
level, and interval widths contract approximately as $E^{-1/2}$, from $4.77$ to
$1.25$ nats.

\begin{figure}[t]
\centering
\includegraphics[width=0.46\textwidth]{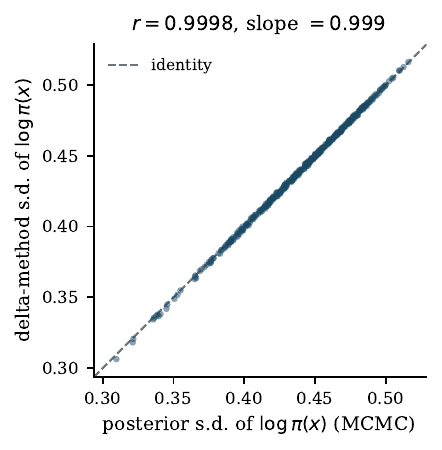}
\caption{Validation of the scenario information identity. Closed-form
delta-method standard deviations against full
posterior standard deviations of $\log\pi(x)$ for $400$ scenarios; the dashed
line is the identity.}
\label{fig:delta}
\end{figure}

Furthermore, Figure~\ref{fig:delta} compares
the closed-form delta-method standard deviation against the full posterior
standard deviation of $\log\pi(x)$ across $400$ randomly chosen scenarios. The
agreement is essentially exact: correlation $r=0.9998$ with regression slope
$0.999$. Because $\widehat{\bSigma}_{\bth}$ is estimated from the same posterior
draws, this checks the linearization step of Eq.~\eqref{eq:deltasd}; it does not
separately validate the Fisher-information form of $\bm{V}$. Practically, the
uncertainty attached to each of thousands of scenarios can be obtained from a
single posterior covariance matrix and one quadratic form per scenario.

The heterogeneous-panel case is taken up in
Section~\ref{sec:ablation}, where it also serves to separate the contribution
of the measurement layer from that of the field.

\subsection{Ablation and misspecification}
\label{sec:ablation}

The simulation above compares \CIRF\ with estimators that lack a probability
model altogether. Two further questions decide how much of the result is due to
the framework and how much would survive contact with data that the model does
not describe. Which component of \CIRF\ produces the gain? And what happens when
the working model is wrong?

\begin{figure}[t]
\centering
\includegraphics[width=0.88\textwidth]{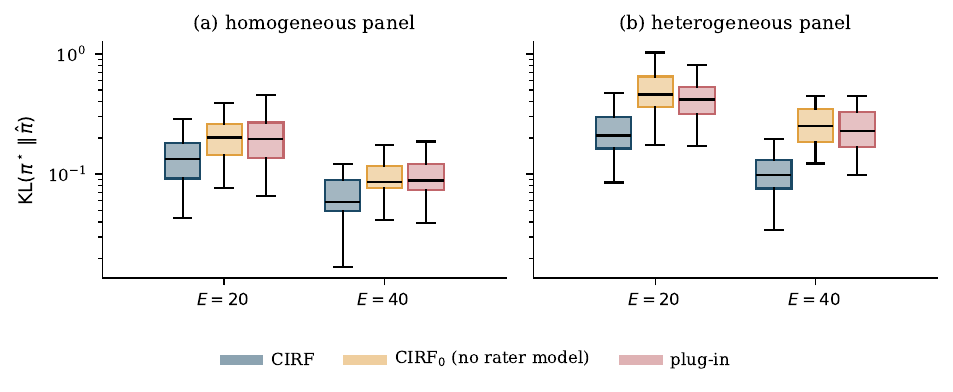}
\caption{Ablation of the measurement layer. Without rater-specific
discrimination and error scale, \CIRF\ performs like the oracle-rescaled
plug-in on homogeneous panels and worse than it on heterogeneous ones}
\label{fig:ablation}
\end{figure}

\paragraph{Ablation of the measurement layer.}
\CIRF\ has two parts: a field over the scenario space, and a measurement model
that treats raters as individuals. To separate them we refit every replicate
with the measurement layer switched off, constraining $\lambda_e\equiv1$ and
replacing the rater-specific error scales by a single $\sigma$ drawn from the
pooled residuals. We denote this estimator $\CIRF_0$; it retains the field, the
prior, the sampler and the exact enumeration, and differs from the full model
only in that it assumes raters are exchangeable. Table~\ref{tab:ablation} and
Figure~\ref{fig:ablation} report $R=60$ replicates at two panel sizes, under
the homogeneous and heterogeneous rater populations of
Section~\ref{sec:sim}.

The result is unambiguous. On homogeneous panels $\CIRF_0$ attains $\KL=0.214$
at $E=20$ and $0.102$ at $E=40$, against $0.210$ and $0.100$ for the
oracle-rescaled plug-in: to three decimal places, the Bayesian field machinery
on its own buys nothing over averaging the ratings. The full model attains
$0.148$ and $0.069$, a reduction of $31$--$32\%$ relative to $\CIRF_0$. On
heterogeneous panels the separation widens and reverses the ordering of the two
baselines: $\CIRF_0$ attains $0.535$ and $0.269$, \emph{worse} than the
oracle-rescaled plug-in at $0.476$ and $0.254$, while the full model attains
$0.256$ and $0.106$. A model that assumes raters are exchangeable when they are
not treats unreliable ratings as though they were informative, and is therefore
penalized more heavily than a simple average, which at least shrinks every rater
toward the panel mean.

We draw the conclusion the ablation licenses, and no more. The contribution of
\CIRF\ is not that scenario distributions are estimated in a Bayesian way; it is
that the elicitation is modelled. Posterior inference over the field is what
makes credible intervals, rank probabilities and the mixture over schools of
thought available, and those are worth having in their own right, but the
improvement in point recovery comes from the rater model.

\begin{table}[!htbp]
\centering\small
\caption{Ablation of the measurement layer, $R=60$ replicates.
$\CIRF_0$ is the full model with $\lambda_e\equiv1$ and a single common error
scale. Columns 3--5 report $\KL(\pi^\star\|\hat\pi)$, column 6 the reduction
achieved by the measurement layer, columns 7--8 Kendall's $\tau$ over the 100
most plausible scenarios and columns 9--10 the coverage of nominal $95\%$
credible intervals.}
\label{tab:ablation}
\begin{tabular}{llrrrcrrrr}
\toprule
 &  & \multicolumn{3}{c}{$\KL(\pi^{\star}\|\hat\pi)$} &  & \multicolumn{2}{c}{Kendall $\tau$} & \multicolumn{2}{c}{95\% coverage} \\
\cmidrule(lr){3-5}\cmidrule(lr){7-8}\cmidrule(lr){9-10}
panel & $E$ & \CIRF & \CIRF$_{0}$ & plug-in & gain & \CIRF & \CIRF$_{0}$ & \CIRF & \CIRF$_{0}$ \\
\midrule
Homogeneous panel & 20 & 0.148 & 0.214 & 0.210 & 31\% & 0.599 & 0.537 & 0.952 & 0.959 \\
 & 40 & 0.069 & 0.102 & 0.100 & 32\% & 0.705 & 0.661 & 0.944 & 0.944 \\
\midrule
Heterogeneous panel & 20 & 0.256 & 0.535 & 0.476 & 52\% & 0.512 & 0.388 & 0.917 & 0.943 \\
 & 40 & 0.106 & 0.269 & 0.254 & 61\% & 0.648 & 0.527 & 0.924 & 0.909 \\
\bottomrule
\end{tabular}

\end{table}

\paragraph{Misspecification.}
We next generate data from three processes the working model does not describe,
and fit it unchanged. In \textbf{M1} each rater uses private response
thresholds, drawn as $c_{es}=a_e+b_ec_s$ with $a_e\sim\mathcal{N}(0,0.4^2)$ and
$\log b_e\sim\mathcal{N}(0,0.25^2)$; the stretch $b_e$ is partly absorbed by
$\lambda_e$, but the shift $a_e$ has no counterpart in the model. In
\textbf{M2} the true energy carries four three-way interactions,
$\gamma\,v(x_k)v(x_l)v(x_j)$ with $\gamma=1.3$, which a pairwise field cannot
represent; the elicitation still reports the pairwise potentials correctly, so
the best attainable divergence is the floor
$\KL(\pi^\star\|\pi_{\bth^\star})$ obtained by the true pairwise parameter. In
\textbf{M3} a fifth of the panel answers uniformly at random. Each scenario uses
$E=30$ and $R=60$ replicates; \textbf{M0} is the correctly specified case for
reference. Table~\ref{tab:misspec} reports the results.

\begin{table}[!htbp]
\centering\small
\caption{Misspecification, $E=30$ and $R=60$ replicates. ``Floor'' is the
divergence attained by the true pairwise parameter and is non-zero only when
the generating field carries three-way interactions. Columns 3--5 report
$\KL(\pi^\star\|\hat\pi)$, columns 6--7 Kendall's $\tau$ over the 100 most
plausible scenarios, and the last column the coverage of nominal $95\%$
credible intervals for \CIRF.}
\label{tab:misspec}
\begin{tabular}{lrrrrrrr}
\toprule
 &  & \multicolumn{3}{c}{$\KL(\pi^{\star}\|\hat\pi)$} & \multicolumn{2}{c}{Kendall $\tau$} &  \\
\cmidrule(lr){3-5}\cmidrule(lr){6-7}
generating process & floor & \CIRF & \CIRF$_{0}$ & plug-in & \CIRF & plug-in & cov. \\
\midrule
correctly specified & --- & 0.103 & 0.156 & 0.150 & 0.659 & 0.588 & 0.939 \\
rater-specific thresholds & --- & 0.100 & 0.159 & 0.156 & 0.660 & 0.581 & 0.950 \\
three-way interactions & 1.188 & 1.295 & 1.337 & 1.231 & 0.283 & 0.274 & 0.421 \\
contaminated panel (20\%) & --- & 0.277 & 0.318 & 0.284 & 0.643 & 0.493 & 0.338 \\
\bottomrule
\end{tabular}

\end{table}

Three readings follow, and only the first is favourable without qualification.

Private response thresholds cost essentially nothing. \CIRF\ attains
$\KL=0.100$ under \textbf{M1} against $0.103$ in the correctly specified case,
and coverage is unchanged at $0.950$. The rater-specific stretch is absorbed by
$\lambda_e$, and the shift, which has no counterpart in the model, averages out
across the panel. The response-style variation the measurement layer was
designed for is therefore handled, and so is the part of it the layer does not
explicitly represent.

Contamination is survived but not absorbed. With a fifth of the panel answering
at random (\textbf{M3}), the divergence rises from $0.103$ to $0.277$. \CIRF\
retains a clear advantage in rank fidelity, $0.643$ against $0.493$ for the
oracle-rescaled plug-in, so the scenario ordering still carries information; but
its advantage in divergence all but disappears, $0.277$ against $0.284$. More
importantly, the coverage of nominal $95\%$ credible intervals falls to
$0.338$. The sampler correctly assigns the uninformative raters large $\sigma_e$
and down-weights them, yet the posterior does not widen enough to account for
how much information the panel has actually lost. Under heavy contamination the
point estimates and the ranking remain usable; the intervals do not.

Structural misspecification is not repaired by better estimation. When the
generating field carries three-way interactions (\textbf{M2}), no pairwise model
can do better than the floor $\KL=1.188$, and every estimator sits close to it:
\CIRF\ at $1.295$, $\CIRF_0$ at $1.337$ and the oracle-rescaled plug-in at
$1.231$. The plug-in is marginally the closest, which is worth stating plainly.
The oracle rescaling is permitted to choose the scalar that best matches the
true measure, and that single degree of freedom can trade overall sharpness
against the missing three-way structure in a way no analyst could reproduce; the
differences among the three are in any case an order of magnitude smaller than
their common distance from a correctly specified fit. Coverage falls to
$0.421$. When the field is the wrong shape, estimating it well is not the
binding constraint, and the intervals again should not be read at face value.

Taken together these results bound the claims of Section~\ref{sec:sim} rather
than extend them. The measurement layer is robust to the response-style
heterogeneity it models and to a reasonable departure from it. It is not a
defence against a panel a substantial fraction of which is uninformative, nor
against a system whose interactions are not pairwise, and in both of those cases
the uncertainty quantification degrades faster than the point estimates do. We
return to the practical consequences in Section~\ref{limit}.

\subsection{Illustrative example: European urban mobility in 2040}
\label{sec:case}

We illustrate the complete workflow on a mobility-transition problem with $K=8$
descriptors of three states each, listed in Table~\ref{tab:descriptors}, giving
$|\X|=6{,}561$ scenarios, $528$ elicitation items and a panel of $E=30$ experts
with $8\%$ item non-response, hence $14{,}573$ observed ratings. The
elicitation data are synthetic, generated from a documented ground-truth field
(Appendix~\ref{app:case}) containing two deliberately constructed schools of
thought that disagree about the consequences of vehicle automation. We use
synthetic data here by design rather than by necessity: it is the only way to
verify that the procedure recovers what it claims to recover. Replication on a
real panel is the natural next step and is discussed in
Section~\ref{sec:conclusions}. Posterior summaries are based on $1{,}000$ draws
after $3{,}000$ burn-in sweeps; a four-chain run gives a maximum split-$\hat R$
of $1.005$ across all $528$ item parameters and a minimum effective sample size
of $1{,}632$ (Appendix~\ref{app:repro}).

\begin{table}[t]
\centering
\small
\caption{Descriptors and states for the urban mobility example. Codes are
used to label scenarios compactly in Table~\ref{tab:top10}.}
\label{tab:descriptors}
\begin{tabular}{llll}
\toprule
\# & Descriptor & States & Codes \\
\midrule
1 & Car ownership        & Low / Moderate / High                 & L, M, H \\
2 & Public transport     & Contracting / Stable / Expanded       & C, S, E \\
3 & Vehicle automation   & Marginal / Partial / Pervasive        & M, P, V \\
4 & Energy prices        & Low / Moderate / High                 & L, M, H \\
5 & Urban form           & Sprawl / Mixed / Compact              & S, M, C \\
6 & Mobility governance  & Fragmented / Coordinated / Public-led & F, C, P \\
7 & Climate policy       & Weak / Moderate / Stringent           & W, M, S \\
8 & Sharing acceptance   & Low / Medium / High                   & L, M, H \\
\bottomrule
\end{tabular}
\end{table}

\begin{figure}[t]
\centering
\includegraphics[width=\textwidth]{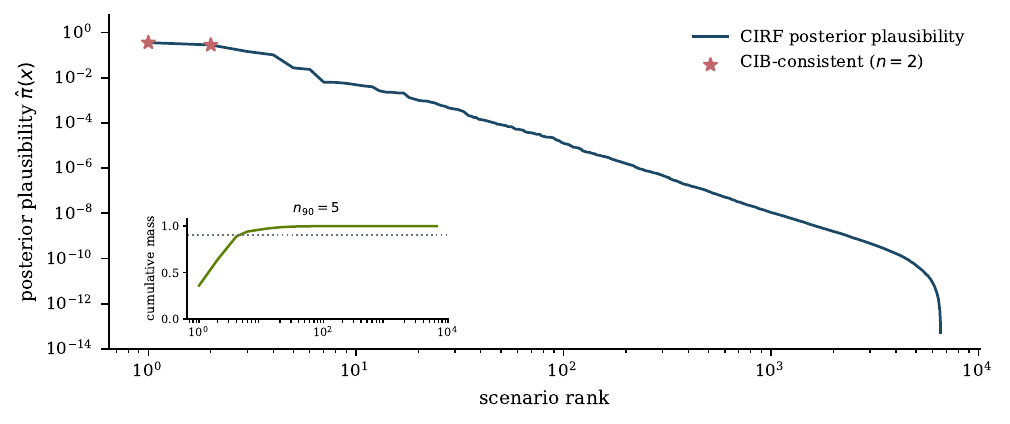}
\caption{Posterior plausibility of all $6{,}561$ scenarios in rank order (log--log
scale). Stars mark the two \CIB-consistent scenarios: the global mode and the
dominant local mode. Inset: cumulative plausibility mass; five scenarios cover $90\%$.}
\label{fig:landscape}
\end{figure}

The fitted field recovers the generating measure closely, $\KL=0.042$ nats
against $0.086$ for the (unrescaled) plug-in estimator. Figure~\ref{fig:landscape} plots the
posterior plausibility of all $6{,}561$ scenarios in rank order. The landscape
spans twelve orders of magnitude and is extremely concentrated: normalized
entropy $\bar H=0.203$, and $n_{90}=5$ scenarios suffice to cover $90\%$ of the
plausibility mass. Relative to the uniform distribution, the entropy falls by
$7.00$ nats; the total correlation, $\mathrm{TC}=4.37$ nats, accounts for about
$62\%$ of this reduction and the marginal judgments for the remaining $38\%$. Most
of the concentration is therefore generated by cross-impacts, the situation in
which an independence-based forecast would be badly wrong.

The comparison with \CIB\ is informative. Applying the consistency test of
Eq.~\eqref{eq:ib} to the fitted field returns exactly two consistent scenarios
(the generating field has three). They are the two highest-ranked scenarios,
the global mode and the dominant local mode, and together carry $64.2\%$ of the
posterior mass. \CIB\ would report these two scenarios with no ordering between
them. \CIRF\ gives point plausibilities of $35.9\%$ and $28.3\%$, but with
credible intervals that overlap substantially (Table~\ref{tab:top10}), so the
data do not firmly order them; \CIB\ would also discard the remaining $35.8\%$ of the mass, including
the third- and fourth-ranked scenarios at $14.5\%$ and $10.3\%$. Whether those
should enter a scenario portfolio is a judgment call; \CIRF\ at least makes it
a visible one.

\begin{table}[t]
\centering
\small
\caption{The ten most plausible scenarios. Codes follow
Table~\ref{tab:descriptors} (descriptor order 1--8). Credible intervals are
posterior $95\%$ intervals for $\pi(x)$; $P(\text{top-}10)$ is the posterior
probability that the scenario belongs to the ten most plausible; the last column
marks \CIB-consistency.}
\label{tab:top10}
\begin{tabular}{rlrrrc}
\toprule
rank & code & $\hat\pi(x)\,[\%]$ & 95\% CrI $[\%]$ & $P(\text{top-}10)$ & CIB \\
\midrule
1 & \texttt{LEVHCPSH} & 35.91 & [11.50, 60.79] & 1.00 & $\checkmark$ \\
2 & \texttt{HCMLSFWL} & 28.29 & [7.32, 55.05] & 1.00 & $\checkmark$ \\
3 & \texttt{LEPHCPSH} & 14.53 & [4.39, 28.75] & 1.00 &  \\
4 & \texttt{HCPLSFWL} & 10.33 & [2.49, 24.16] & 1.00 &  \\
5 & \texttt{HCVLSFWL} & 2.73 & [0.63, 7.19] & 1.00 &  \\
6 & \texttt{LEMHCPSH} & 2.34 & [0.69, 5.17] & 1.00 &  \\
7 & \texttt{LEVHCCSH} & 0.64 & [0.17, 1.60] & 0.70 &  \\
8 & \texttt{LEPHCCSH} & 0.62 & [0.16, 1.57] & 0.69 &  \\
9 & \texttt{HCMLSCWL} & 0.57 & [0.13, 1.42] & 0.68 &  \\
10 & \texttt{HCPLSCWL} & 0.49 & [0.11, 1.30] & 0.54 &  \\
\bottomrule
\end{tabular}

\end{table}

Table~\ref{tab:top10} lists the ten leading scenarios with credible intervals.
The intervals are wide---the leading scenario's plausibility is
$35.9\%$ with a $95\%$ interval of $[11.5,\,60.8]\%$---which is the honest
consequence of inferring $128$ canonical parameters from $30$ experts. Rank
stability is nonetheless high where it matters: the top six scenarios belong to
the top ten in every posterior draw, while ranks seven to ten do so with
probability $0.54$--$0.70$. A conventional analysis reporting a point ranking
would have presented ranks seven and eight as established findings; here they are
visibly provisional.

Substantively, the landscape is organized into two macro-regimes. The leading
scenario \texttt{LEVHCPSH} combines low car ownership, expanded public transport,
high energy prices, compact urban form, public-led governance, stringent climate
policy and high sharing acceptance; the second, \texttt{HCMLSFWL}, is its mirror
image on every one of those descriptors. The system, as the panel understands it,
admits essentially two coherent futures, and mixed configurations are strongly
suppressed.

\begin{figure}[t]
\centering
\includegraphics[width=\textwidth]{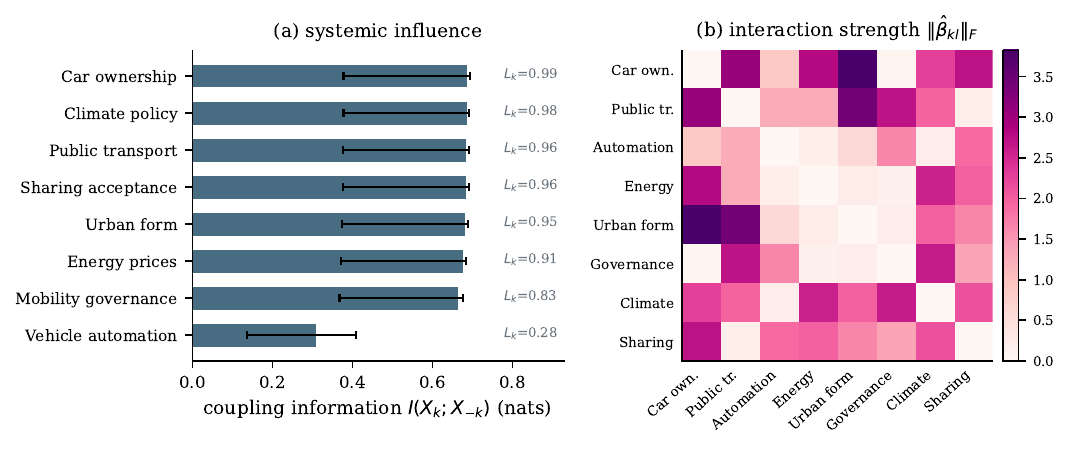}
\caption{(a) Coupling information $I(X_k;X_{-k})$ with $95\%$ credible intervals;
the annotation gives the lock-in ratio $L_k$ of Eq.~\eqref{eq:lock}. Seven
descriptors are almost fully determined by the rest of the system; vehicle
automation is not. (b) Posterior interaction strength $\|\hat\beta_{kl}\|_F$
between descriptor pairs.}
\label{fig:influence}
\end{figure}

Figure~\ref{fig:influence} and Table~\ref{tab:influence} quantify each
descriptor's entanglement with the rest of the system. Seven of the eight
descriptors have lock-in ratios $L_k$ between $0.83$ and $0.99$: given the states
of the others, they are almost fully determined. Vehicle automation is the
exception, with $H(X_k)=1.084$ (against a maximum of $\log3=1.099$), coupling
information of only $0.308$ nats and $L_k=0.284$. Automation is thus the only
descriptor that the pooled field leaves largely undetermined: whichever
macro-regime materializes, the panel's judgments do not determine how far
automation proceeds within it. It also has by far the highest directional
asymmetry with its strongest partner, $A_{kl}=0.38$ against $0.05$--$0.17$ for
the other descriptors, indicating that experts treat automation as a
driver of other descriptors more than as something driven by them---the
one relationship in this application that a symmetric field represents least
faithfully.

\begin{table}[htbp]
  \centering
  \caption{Descriptor diagnostics, ordered by lock-in ratio $L_k$. $H(X_k)$ is the posterior marginal entropy (maximum $\log 3 = 1.099$), $I(X_k;X_{-k})$ the coupling information with its $95\%$ credible interval, and $A_{kl}$ the directional asymmetry with the strongest partner.}
  \label{tab:influence}
  \resizebox{\linewidth}{!}{%
    \begin{tabular}{lrrrrlrr}
      \toprule
      descriptor & $H(X_k)$ & $I(X_k;X_{-k})$ & 95\% CrI & $L_k$ & strongest partner & $\|\hat\beta\|_F$ & $A_{kl}$ \\
      \midrule
      Car ownership & 0.690 & 0.686 & [0.378, 0.693] & 0.994 & Urban form & 3.82 & 0.08 \\
      Climate policy & 0.699 & 0.685 & [0.378, 0.692] & 0.980 & Mobility governance & 2.62 & 0.09 \\
      Public transport & 0.711 & 0.684 & [0.377, 0.691] & 0.961 & Urban form & 3.40 & 0.08 \\
      Sharing acceptance & 0.715 & 0.684 & [0.377, 0.691] & 0.957 & Car ownership & 2.71 & 0.12 \\
      Urban form & 0.719 & 0.682 & [0.374, 0.690] & 0.948 & Car ownership & 3.82 & 0.08 \\
      Energy prices & 0.744 & 0.676 & [0.372, 0.684] & 0.909 & Car ownership & 2.78 & 0.17 \\
      Mobility governance & 0.799 & 0.664 & [0.368, 0.676] & 0.831 & Public transport & 2.70 & 0.05 \\
      Vehicle automation & 1.084 & 0.308 & [0.137, 0.408] & 0.284 & Sharing acceptance & 1.89 & 0.38 \\
      \bottomrule
    \end{tabular}%
  }
\end{table}

\begin{figure}[t]
\centering
\includegraphics[width=\textwidth]{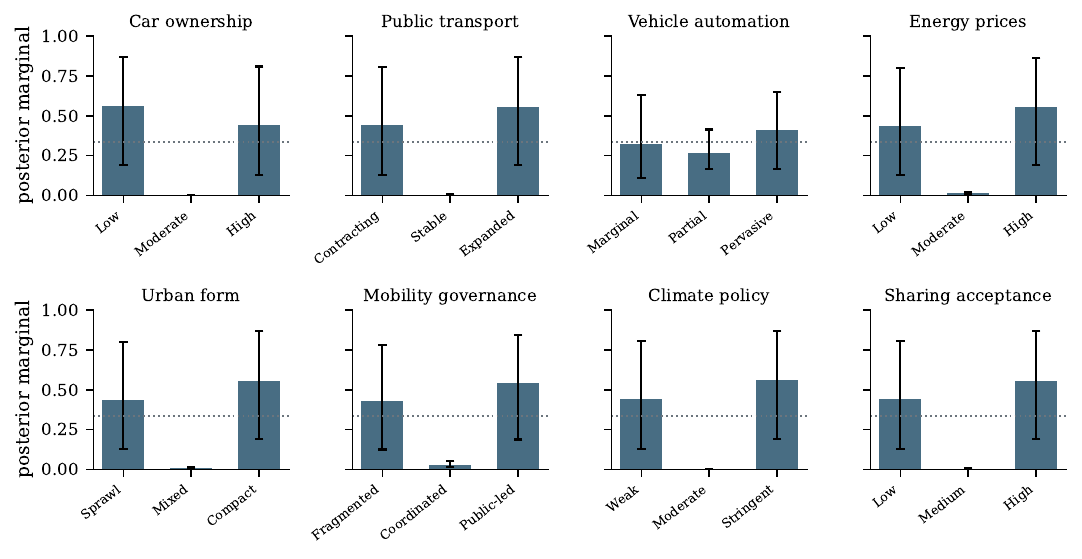}
\caption{Posterior descriptor marginals with $95\%$ credible intervals; dotted
lines mark the uniform value $1/3$. Near-uniform marginals coexist with a highly
concentrated joint measure, because the information resides in the interactions.}
\label{fig:marginals}
\end{figure}

Figure~\ref{fig:marginals} shows the posterior descriptor marginals. The
bimodality of the landscape leaves most marginals near $50/50$ between the two
extreme states with the intermediate state suppressed---a pattern that a
marginal-only analysis would misread as ``no information'', when in fact the
system is highly determined conditionally. This is a concrete illustration
of why $\mathrm{TC}$ and $L_k$ belong in the standard reporting set.

\begin{figure}[t]
\centering
\includegraphics[width=0.48\textwidth]{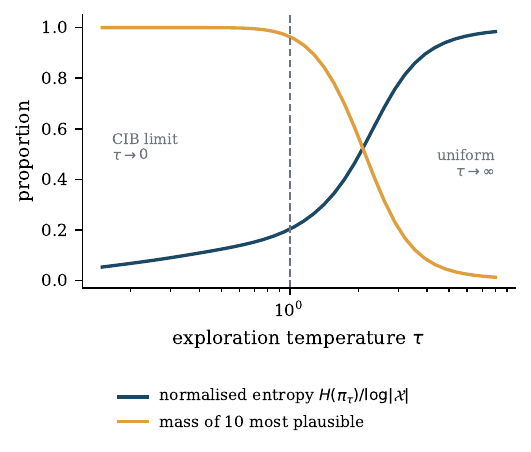}
\caption{Effect of the exploration temperature $\tau$ on normalized entropy and
on the mass held by the ten most plausible scenarios. The estimation value
$\tau=1$ is marked; $\tau\to0$ recovers the \CIB\ limit.}
\label{fig:temperature}
\end{figure}

Figure~\ref{fig:temperature} traces the field across exploration temperatures, where at $\tau\to0$ the measure collapses
onto the \CIB\ modes; at $\tau=1$ the ten leading scenarios hold $95\%$ of the
mass; by $\tau\approx2.9$ that share has fallen to $23\%$ and the normalized
entropy has risen to $0.76$. An analyst who wants a wider exploratory portfolio can obtain one
by raising $\tau$---and, crucially, can report the value used, making the
breadth of the scenario set an explicit and auditable choice rather than an
artifact of where the consistency threshold happened to fall.

\begin{figure}[t]
\centering
\includegraphics[width=\textwidth]{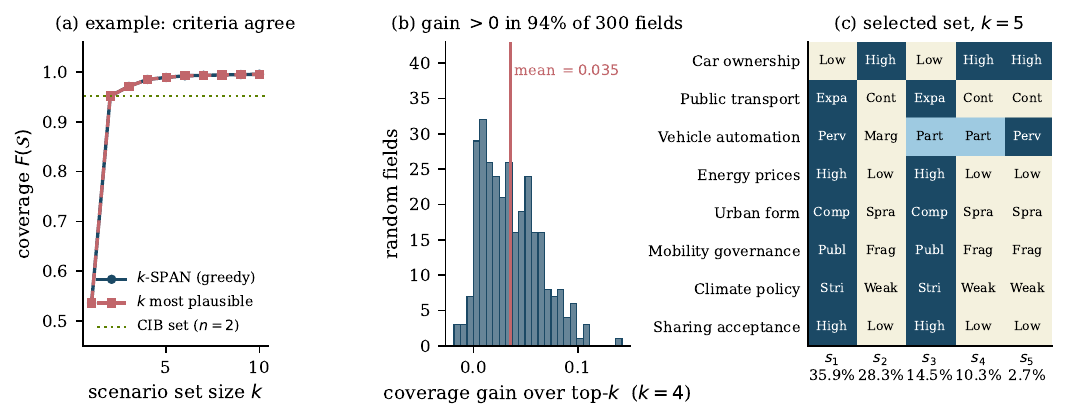}
\caption{Scenario-set selection. (a) Coverage curves for the illustrative example:
\kspan\ and top-$k$ coincide, and both exceed the \CIB-consistent set at $k=2$.
(b) Across $300$ independently generated fields, \kspan\ improves on top-$k$
selection by more than $0.001$ in $93.7\%$ of cases ($k=4$). (c) The selected set of five
scenarios; columns are annotated with posterior plausibility.}
\label{fig:kspan}
\end{figure}

Figure~\ref{fig:kspan} and Table~\ref{tab:kspan} apply \kspan. In this
example, the greedy solution coincides with taking the $k$ most plausible
scenarios, because the two macro-regimes are far apart in Hamming distance and
the measure is dominated by them; two scenarios already achieve coverage
$F=0.952$, and the marginal gain from a third is $0.020$. We report the
coincidence rather than suppress it: when a landscape is strongly bimodal,
plausibility ranking already provides a diverse set, and \kspan\ reproduces it.

The two criteria are not generally equivalent. We generated $300$ fields with
$K=6$ descriptors of three states, parameters drawn as in Section~\ref{sec:sim},
and temperatures drawn log-uniformly on $[0.8,3]$. \kspan\ improved coverage over
top-$k$ selection by more than $0.001$ in $93.7\%$ of these fields at $k=4$, with a mean gain of $0.035$ and a maximum of $0.142$;
in $78.3\%$ of fields the gain exceeds one coverage point
(Figure~\ref{fig:kspan}b). Selecting by plausibility alone is therefore adequate
for bimodal systems and materially suboptimal for landscapes with clustered
modes, and the analyst cannot know which case applies without computing $F$.

\begin{table}[t]
\centering
\footnotesize
\caption{The \kspan\ scenario set. $F(\Xs_k)$ is cumulative
plausibility-weighted coverage, Eq.~\eqref{eq:coverage}; ``gain'' is the marginal
contribution of each addition. Descriptor states follow the order of
Table~\ref{tab:descriptors}.}
\label{tab:kspan}
\begin{tabular}{llrrr}
\toprule
set & descriptor states & $\hat\pi\,[\%]$ & $F(\mathcal{S}_k)$ & gain \\
\midrule
$s_{1}$ & Low, Expa, Perv, High, Comp, Publ, Stri, High & 35.91 & 0.536 & 0.536 \\
$s_{2}$ & High, Cont, Marg, Low, Spra, Frag, Weak, Low & 28.29 & 0.952 & 0.416 \\
$s_{3}$ & Low, Expa, Part, High, Comp, Publ, Stri, High & 14.53 & 0.971 & 0.020 \\
$s_{4}$ & High, Cont, Part, Low, Spra, Frag, Weak, Low & 10.33 & 0.985 & 0.014 \\
$s_{5}$ & High, Cont, Perv, Low, Spra, Frag, Weak, Low & 2.73 & 0.989 & 0.004 \\
\bottomrule
\end{tabular}

\end{table}

The composition of the selected set is itself a finding. After the two
macro-regimes are represented ($s_1$, $s_2$), every further addition differs from
one of them only in the automation descriptor ($s_3$, $s_4$, $s_5$). The
selection procedure, which knows nothing about the generating structure,
independently identifies the same degree of freedom that the influence
diagnostics flagged.

\begin{figure}[t]
\centering
\includegraphics[width=\textwidth]{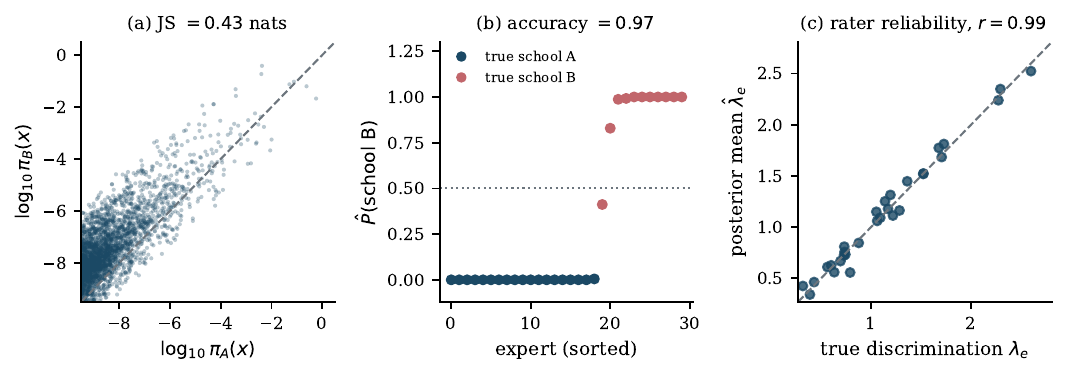}
\caption{Latent schools of thought. (a) Scenario plausibilities under the two
fitted schools; points far from the diagonal are futures on which the panel is
divided. (b) Posterior membership probabilities against true group;
$96.7\%$ accuracy. (c) Recovery of expert discrimination parameters.}
\label{fig:schools}
\end{figure}

Fitting the two-component mixture of Section~\ref{sec:mixture} recovers the
planted division of the panel with $96.7\%$ membership accuracy
(Figure~\ref{fig:schools}b). The two schools imply genuinely different scenario
landscapes: the Jensen--Shannon divergence between them is $0.425$ nats against a
maximum of $\log2=0.693$, and Figure~\ref{fig:schools}a shows scenarios whose
plausibility differs by several orders of magnitude between the two readings.
The disagreement is concentrated exactly where the single-field analysis found
slack---automation---so the apparent ``freedom'' of that descriptor in the
pooled field is, at least in part, averaged-away dissensus rather than genuine
systemic indeterminacy. This is a distinction that no consensus statistic
computed on raw ratings can draw, and it is a strong argument for fitting the
mixture routinely rather than only when disagreement is suspected.

Figure~\ref{fig:schools}c validates the measurement layer: posterior
discriminations $\hat\lambda_e$ correlate with their true values at $r=0.991$, so
the model does identify which experts are providing sharply discriminating
judgments and which are compressing toward the neutral category.

\subsection{What the reported quantities depend on}
\label{sec:sensitivity}

Two conventions enter every number reported above. The exploration temperature
was fixed at $\tau=1$ for estimation, and the latent scale was anchored by
placing the cut-points of Eq.~\eqref{eq:cuts} at unit spacing. Neither is
estimated from data, and a reader is entitled to ask which conclusions would
change if they were set differently.

The two conventions are in fact one. Multiplying every cut-point by a constant
$c>0$ rescales the latent utilities by $c$, hence the recovered canonical
parameter by $c$, and
$\pi_{c\bth,\tau}=\pi_{\bth,\tau/c}$: a change in the unit of the elicitation
instrument is exactly a change in temperature. It is therefore enough to vary
$\tau$ over a range wide enough to cover any defensible alternative anchoring,
which we take to be $\tau\in[0.25,4]$, a sixteen-fold span.

Two of the reported outputs are invariant, and not as a matter of degree.
Because $\pi_{\bth,\tau}(x)$ is a strictly increasing transform of
$U_{\bth}(x)$ for every $\tau>0$, the ordering of scenarios by plausibility does
not depend on $\tau$ at all; the rank correlation with the $\tau=1$ ordering is
exactly $1$ at every grid point. The \CIB-consistent set depends on $\bth$
alone through Eq.~\eqref{eq:ib} and is likewise unaffected, remaining the same
two scenarios throughout. Anything stated in ordinal terms, which scenarios lead,
which are consistent, which lie above a given rank, therefore carries no
dependence on the convention.

Three outputs do depend on it, substantially. Over $\tau\in[0.25,4]$ the
normalized entropy runs from $0.080$ to $0.901$, the plausibility of the leading
scenario from $0.705$ to $0.014$, and $n_{90}$ from $2$ scenarios to $4{,}134$.
Even over the narrow band $\tau\in[0.75,1.25]$, which corresponds to a
$\pm25\%$ error in the anchoring of the scale, $n_{90}$ moves from $4$ to $10$
and the leading plausibility from $0.433$ to $0.294$. The headline statement of
Section~\ref{sec:case}, that five scenarios carry $90\%$ of the mass, is thus a
statement about a measure calibrated to a particular instrument, not a
convention-free property of the system. We report it as such.

\begin{figure}[!htbp]
\centering
\includegraphics[width=\textwidth]{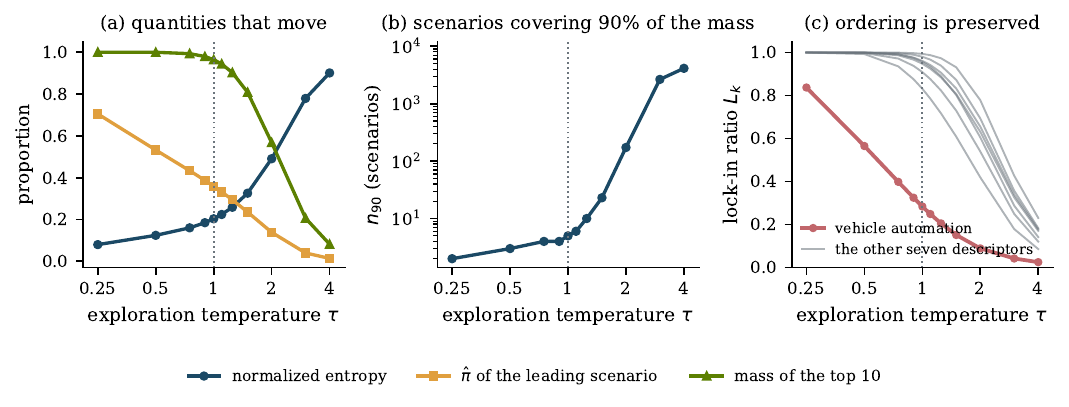}
\caption{Dependence of the reported quantities on the exploration temperature,
for the fitted field of Section~\ref{sec:case}. (a) Entropy and concentration
measures. (b) The number of scenarios covering $90\%$ of the mass, on a log
scale. (c) Lock-in ratios: the values move, the ordering does not, and vehicle
automation is lowest at every temperature. The dotted line marks the estimation
value $\tau=1$}
\label{fig:sensitivity}
\end{figure}

The intermediate case is the one that matters most for how the framework is
used. The lock-in ratios $L_k$ are not invariant in value: vehicle automation
falls from $0.84$ at $\tau=0.25$ to $0.03$ at $\tau=4$, and the other seven
descriptors fall with it. Their \emph{ordering}, however, is almost perfectly
stable. The rank correlation with the $\tau=1$ ordering never drops below
$0.93$ over the whole range and is exactly $1$ for
$\tau\in[0.9,1.25]$, and vehicle automation has the lowest lock-in ratio of the
eight descriptors at every single temperature examined
(Figure~\ref{fig:sensitivity}c). The \kspan\ set is equally stable: the same
five scenarios are selected for every $\tau\le2$, with the first substitution
appearing only at $\tau=3$. The substantive readings of
Section~\ref{sec:case}, that one descriptor is the free dimension of the system
and that a particular five-scenario set spans the landscape, therefore survive
the convention even though the numbers attached to them do not.

\begin{table}[!htbp]
\centering\small
\caption{Sensitivity to the exploration temperature. ``Rank'' is Kendall's
$\tau$ between the scenario ordering and the ordering at $\tau=1$;
$|\mathcal{C}|$ is the size of the \CIB-consistent set; ``$k$-SPAN'' is the
overlap of the selected five-scenario set with the one selected at $\tau=1$;
``$L_k$ rank'' is Kendall's $\tau$ between the lock-in ordering of the eight
descriptors and the ordering at $\tau=1$.}
\label{tab:sens_tau}
\begin{tabular}{rrrrrrrr}
\toprule
$\tau$ & $H/\log|\X|$ & $n_{90}$ & $\hat\pi(x_{(1)})$ & rank & $|\mathcal{C}|$ & $k$-SPAN & $L_k$ rank \\
\midrule
0.25 & 0.080 & 2 & 0.705 & 1.000 & 2 & 5/5 & 0.929 \\
0.50 & 0.124 & 3 & 0.532 & 1.000 & 2 & 5/5 & 0.929 \\
0.75 & 0.160 & 4 & 0.433 & 1.000 & 2 & 5/5 & 0.929 \\
0.90 & 0.185 & 4 & 0.387 & 1.000 & 2 & 5/5 & 1.000 \\
1.00 & 0.203 & 5 & 0.359 & 1.000 & 2 & 5/5 & 1.000 \\
1.10 & 0.224 & 6 & 0.332 & 1.000 & 2 & 5/5 & 1.000 \\
1.25 & 0.258 & 10 & 0.294 & 1.000 & 2 & 5/5 & 1.000 \\
1.50 & 0.326 & 23 & 0.236 & 1.000 & 2 & 5/5 & 0.929 \\
2.00 & 0.491 & 173 & 0.139 & 1.000 & 2 & 5/5 & 0.929 \\
3.00 & 0.779 & 2651 & 0.040 & 1.000 & 2 & 4/5 & 0.929 \\
4.00 & 0.901 & 4134 & 0.014 & 1.000 & 2 & 2/5 & 0.929 \\
\bottomrule
\end{tabular}

\end{table}

Finally, the number of response categories is itself a design choice. We
repeated the recovery experiment with the same generating fields and rater
population but with the ordinal instrument set to five, seven and nine
categories, fitting each with the matching cut-points
(Table~\ref{tab:sens_scale}, $R=40$ replicates, $E=30$). Recovery degrades
monotonically with coarseness but mildly: the divergence rises from $0.088$
with nine categories to $0.093$ with the seven-category scale standard in
\CIB\ practice and $0.110$ with five, and rank fidelity falls from $0.694$ to
$0.665$. The ratio $\|\hat\bth\|/\|\bth^{\star}\|$ stays between $0.955$ and
$0.975$ in all three, confirming that the cut-points do anchor the latent unit
as intended rather than leaving the scale to drift, and the lock-in ordering
correlates with the truth at $0.885$ or better throughout. A seven-point scale
is therefore adequate; a finer one buys a little, a coarser one costs a little,
and none of the three changes what the analysis concludes.

\begin{table}[!htbp]
\centering\small
\caption{Sensitivity to the ordinal instrument, $E=30$ and $R=40$ replicates.
The generating field and rater population are held fixed and only the number of
response categories changes. The last column reports the ratio of the norm of
the recovered canonical parameter to that of the truth.}
\label{tab:sens_scale}
\begin{tabular}{lrrrr}
\toprule
ordinal instrument & $\mathrm{KL}$ & Kendall $\tau$ & corr$(L_k)$ & $\|\hat\theta\|/\|\theta^\star\|$ \\
\midrule
5 categories & 0.110 & 0.665 & 0.885 & 0.955 \\
7 categories (default) & 0.093 & 0.687 & 0.910 & 0.971 \\
9 categories & 0.088 & 0.694 & 0.921 & 0.975 \\
\bottomrule
\end{tabular}

\end{table}

\section{Discussion}
\label{sec:discussion}

\subsection{Cross-impact matrix as a canonical parameter}

In this paper, recognizing Eq.~\eqref{eq:energy} as the canonical parameter of a discrete exponential family
converts a bespoke methodological tradition into an instance of a well-understood
statistical object, and everything that is standard for exponential families
becomes available: a likelihood, estimators with known asymptotics, credible
intervals, model comparison, diagnostics, and closed-form sensitivity analysis.
Five specific changes are worth drawing out:

(1) Scenarios acquire an ordering, and the ordering acquires error bars. The practical complaint about \CIB\ is not that consistency is the wrong
criterion but that consistency is binary. In the example of
Section~\ref{sec:case}, two scenarios pass the test and $6{,}559$ fail; yet the
third-ranked scenario carries $14.5\%$ of the plausibility mass, more than half
of what the second-ranked consistent scenario carries. Reporting it as simply
``inconsistent'' discards information the panel supplied. Conversely, the two
consistent scenarios differ in plausibility by a factor that the credible
intervals show to be poorly determined---$[11.5,60.8]\%$ against
$[7.3,55.1]\%$. Both facts are actionable, and neither is visible without a
measure.

(2) The number of scenarios becomes a decision rather than an outcome.
In \CIB\ the size of the consistent set is an emergent property of the matrix,
and applications routinely report having to adjust judgments because the method
returned one scenario or eighty. The
consistent set is the set of local maxima of a rugged energy landscape, and small
perturbations of the matrix create and destroy local maxima. \CIRF\ replaces this
fragility with two explicit controls---the exploration temperature $\tau$,
whose effect on the breadth of the scenario set is monotone and quantified, and the set size $k$, whose marginal value is read
off the coverage curve. The analyst still chooses; the choice is now recorded and
defensible.

(3) Expert heterogeneity stops being a nuisance and becomes a parameter.
Standard cross-impact practice aggregates panel judgments by averaging,
implicitly assuming that experts differ only by independent noise of common
variance. The simulation results show what this costs. Because the mean ordinal
response is a nonlinear, saturating function of the latent judgment, averaged
over experts of differing discrimination and noise, the plug-in estimator retains
a bias that additional experts do not remove; this
is why its relative disadvantage grows with $E$ (Table~\ref{tab:sim}) and why it
widens on heterogeneous panels (Table~\ref{tab:ablation}). The ablation of
Section~\ref{sec:ablation} puts the point sharply: with the measurement layer
removed, \CIRF\ performs no better than the average it was meant to improve
upon. The hierarchical measurement layer is not statistical decoration; under
the model, it is what makes the estimate consistent, and it is where the
empirical gain comes from.

(4) Disagreement can be measured in the space of futures.
Consensus in Delphi and foresight work is conventionally measured on the raw
ratings---interquartile ranges, coefficients of variation, agreement indices.
Equation~\eqref{eq:js} measures it instead on the induced scenario landscapes,
and the two can diverge sharply in both directions: panels may differ on many
matrix cells while implying near-identical landscapes, or agree on almost every
cell except one pivotal relationship and imply wholly different futures. The
example is a case of the latter. It also illustrates a failure mode of
pooling: the pooled field represented automation as a free dimension of the
system, when in fact the panel was divided about it. An analyst reading only the
pooled result would have concluded that automation is where strategy has room to
maneuver; the correct conclusion is that the panel does not know, and that
resolving the disagreement is the highest-value next step in the elicitation.
The distinction between systemic indeterminacy and unresolved
dissensus seems to us methodologically important and, as far as we can tell, new
to this literature.

(5) Uncertainty has a geometry.
The scenario information identity says that the elicitation-induced variance of
a scenario's log-plausibility is a quadratic form in the deviation of its feature
vector from the field mean. The uncomfortable implication is that the
scenarios foresight exercises exist to explore---the extreme, surprising,
strategically interesting ones---are systematically those whose plausibility is
least well determined by any panel of feasible size. This is not a defect of
\CIRF; it is a property of the inferential problem that \CIRF\ makes visible, and it argues for reporting extreme scenarios with their
intervals rather than with point plausibilities.

\subsection{Relation to the wider literature}

\CIRF\ is closest in spirit to the probabilistic cross-impact line of
\citet{gordon1968}, \citet{godet2000} and, most recently, \citet{roponen2023},
all of which aim at a joint distribution over scenarios. The difference is the
route taken. Those methods elicit probabilistic statements and enforce coherence
by optimization, which yields a distribution but not a model: the panel supplies
constraints, and there is no sampling framework within which to ask how much the
answer would change with different experts. \CIRF\ elicits the same ordinal
judgments that \CIB\ already collects---an important practical point, since it
requires no change to established elicitation protocols---and treats them as
noisy measurements of model parameters. Coherence is then automatic, because a
Gibbs measure is a probability distribution by construction rather than by
constraint satisfaction.

Relative to structural approaches such as \textsc{micmac} \citep{godet2000} and
\textsc{exit} \citep{panula2018}, which characterize descriptors by direct and indirect
influence computed from the matrix, \CIRF's coupling information
(Eq.~\eqref{eq:coupling}) is a property of the induced measure rather than of the
matrix, and therefore accounts for the full system of interactions rather than
for path-counting approximations to it. The lock-in ratio has no counterpart we are aware of. Its advantage over the
coupling information is that it is scale-free: dividing by $H(X_k)$ makes
descriptors with different numbers of states, or with very different marginal
uncertainty, directly comparable. The methodological ingredients are individually standard---Potts models
\citep{potts1952}, pseudo-likelihood \citep{besag1974,besag1975}, ordered-probit
data augmentation \citep{albert1993}, greedy submodular maximization
\citep{nemhauser1978}. The contribution is the recognition that scenario
construction is inference in a discrete graphical model, and the
consequent transfer of well-established statistical machinery into a field
that has largely operated without it.

\subsection{Practical use}
\label{sec:practical}

The framework is intended to be used, and its requirements are modest. Because
it consumes the same ordinal cross-impact ratings that \CIB\ already collects,
adopting it requires no change to elicitation protocols, only that individual
ratings be retained rather than averaged. We see five direct uses.

Firstly, policy and strategy
documents typically present three or four scenarios as if equally credible.
\CIRF\ supplies, for each reported scenario, a plausibility with a credible
interval and the probability that it ranks among the top $n$. This lets a
ministry, regulator or company distinguish scenarios that are robustly central
from those whose standing depends on a particular panel, and it gives reviewers
of a foresight exercise an explicit basis for scrutiny. Moreover, descriptors with a low lock-in ratio
$L_k$ are those the rest of the system does not determine. They are natural
early-warning indicators: observing their evolution is most informative about
which future is unfolding. In the example, this would direct monitoring effort to
vehicle automation rather than to descriptors that move together with the
macro-regime. Descriptors with high $L_k$ can instead be monitored jointly, since
any one of them signals the regime.

Specifically, the posterior identifies experts
whose ratings are noisy or compressed ($\lambda_e$, $\sigma_e$), the pairs of
descriptors on which the panel is divided (the mixture analysis and
Eq.~\eqref{eq:js}), and the scenarios whose plausibility is least well determined
(Eq.~\eqref{eq:deltasd}). A subsequent Delphi round can target exactly these
items, and the width of the credible intervals indicates whether recruiting
further experts is worthwhile. Where the mixture reveals distinct schools of
thought, it is more useful to report their scenario landscapes separately than a
consensus that no group holds. Moreover, a calibrated measure over $\X$ allows plans to be
evaluated against the whole scenario distribution rather than against a few
hand-picked futures: expected performance under $\pi$, worst-case performance
over the \kspan\ set, or robustness across the credible set of measures. The
exploration temperature $\tau$ gives a transparent way to widen the set of
futures considered when a more precautionary exercise is required.
Finally, every output of \CIRF\ is a reproducible function
of the ratings, the priors and $\tau$. This matters for public-sector foresight,
where the reasoning behind scenarios is increasingly expected to be documented,
and it allows existing \CIB\ datasets to be reanalyzed retrospectively.

The application domains are those in which cross-impact methods are already
used: energy and climate transitions, mobility and infrastructure planning,
technology assessment, public-health preparedness, and supply-chain and
geopolitical risk. In each, the typical study considers between eight and twelve
descriptors with two to four states, well within the range where every quantity
in this paper is computed exactly.

\section{Conclusions and future work}
\label{sec:conclusions}

Cross-impact analysis existed for fifty years primarily as a qualitative method reliant on quantitative notation. This paper reveals that the underlying notation corresponds exactly to a discrete exponential family. Formalizing this relationship converts scenario construction into a formal inferential problem with a likelihood, estimators, credible intervals, and approximation guarantees for scenario selection. The framework we called \CIRF\ makes four claims that the preceding sections
support. The plausibility of every scenario in the space is computable, exactly,
for the descriptor counts used in applied foresight, and \CIB's consistent set is
recovered as the zero-temperature limit of the resulting measure, so nothing is lost relative to established practice.
Elicitation error propagates: modeling experts as raters with individual
discrimination and error scale reduces divergence from the true plausibility
measure by $11$--$43\%$ against an oracle-rescaled plug-in, and by $52$--$61\%$
on heterogeneous panels, while yielding intervals with $94$--$95\%$ empirical
coverage. An ablation locates the gain precisely: with the measurement layer
removed the framework performs no better than the average it replaces. Scenario-level uncertainty has a closed form, given by the
scenario information identity, whose linearization was validated to $r=0.9998$, which makes
sensitivity analysis over thousands of scenarios a single matrix computation.
And the choice of which scenarios to report becomes a submodular optimization
problem with a $(1-1/e)$ guarantee and a visible diminishing-returns curve.

The illustrative example shows the kind of finding the framework makes available.
An eight-descriptor mobility system resolved into two macro-regimes covering
$90\%$ of plausibility mass in five scenarios at the estimation temperature;
seven descriptors were effectively locked to those regimes while
one---vehicle automation---was not, at every temperature examined; and the
mixture analysis showed that this apparent freedom was in substantial part an
artifact of averaging two schools of thought that disagreed about exactly that
descriptor. The distinction between a system that is genuinely indeterminate and
a panel that is divided is invisible to consensus statistics computed on raw
ratings, and it changes what an analyst should do next. For practitioners, the framework turns a cross-impact study into a set of
decision-ready outputs: scenario probabilities with credible intervals, a
justified number and choice of scenarios to report, indicators worth monitoring,
and a diagnosis of where the expert panel is divided or unreliable
(Section~\ref{sec:practical}). All of these are obtained from ratings that
existing cross-impact exercises already collect.

\subsection{Limitations}
\label{limit}
The following limitations require explicit statement, given that the formal apparatus of the framework implies broader guarantees than it actually yields. Firstly, the measure
$\pi_{\bth,\tau}$ summarizes the internal coherence of a panel's judgments about
which configurations hang together. It is calibrated with respect to the
elicitation model, not with respect to the world. No cross-impact method,
\CIRF\ included, can convert expert opinion into a frequency, and the framework
inherits every bias---anchoring, availability, groupthink, selection of the
panel---present in the elicitation. What \CIRF\ adds is that panel-induced
statistical uncertainty is now separated from these substantive
uncertainties instead of being confounded with them.

Second, Eq.~\eqref{eq:energy} is a pairwise field.
Genuine three-way effects---a relationship between two descriptors that
reverses depending on the state of a third---are not representable, and will be
absorbed into the pairwise terms as bias. Scenario M2 of
Section~\ref{sec:ablation} quantifies the cost: with four three-way terms in
the generating field, no pairwise estimator can fall below $\KL=1.188$, an
order of magnitude above the correctly specified case, and the differences
among estimators become negligible beside that floor. Higher-order potentials
are a straightforward extension of the exponential family, but the elicitation
burden grows as $O(K^3m^3)$ and quickly exceeds what a panel can supply.

Third, the field requires symmetric potentials, while elicitation
is naturally directed. Eq.~\eqref{eq:symm} averages the two directions and
Eq.~\eqref{eq:asym} reports what was discarded, but where $A_{kl}$ is large the
equilibrium reading of the model is correspondingly weaker. In the example,
this affected precisely the descriptor of greatest substantive interest, which is
a caution rather than a coincidence: descriptors that experts see as drivers will
tend to have high asymmetry.

Fourth, the number of cross-impact items grows as $O(K^2m^2)$, a burden shared
with \CIB\ and inherited rather than solved. The hierarchical
prior and support for partial designs mitigate it---each expert can rate a
subset of pairs, with the model pooling across the panel---but a study with
$K=15$ remains a substantial undertaking. Exact enumeration covers $|\X|\lesssim10^6$, which accommodates many published
studies but not all. Beyond that, the approximations
listed in Section~\ref{sec:method} apply, and the exact credible intervals
reported here would become Monte Carlo approximations with their own error.

Fifth, the measurement model uses cut-points common to all raters, so response
styles that shift or stretch the scale are only partly captured by $\lambda_e$
and $\sigma_e$. Scenario M1 of Section~\ref{sec:ablation} suggests this costs
little in practice, but rater-specific thresholds remain a natural refinement,
as does a mixture with the number of schools and the mixing weights estimated
rather than fixed.

Sixth, and most consequentially for how the output should be read, the
uncertainty quantification degrades faster than the point estimates when the
working model is wrong. Under a panel a fifth of which answers at random, the
scenario ordering remains informative but the coverage of nominal $95\%$
credible intervals falls to $0.338$; under a field with three-way interactions
it falls to $0.421$ (Table~\ref{tab:misspec}). The intervals are calibrated
with respect to the elicitation model, and they do not widen to acknowledge
that the model itself may be misspecified. Posterior predictive checks on the
observed ratings are the natural safeguard and should accompany any applied
use.

Finally, the illustrative example demonstrates that the
machinery recovers a known truth; it does not demonstrate that the machinery
produces useful findings on real panels. That claim requires real data, and we
regard it as the single most important item of further work.

\subsection{Future work}

The immediate priority is replication on elicitation
data from a live foresight study. Because \CIRF\ consumes exactly the ordinal
cross-impact matrix that \CIB\ already collects, existing datasets can be
reanalyzed without new fieldwork, which makes a retrospective comparison across
published \CIB\ studies feasible and informative: \textit{how many reported consistent
scenarios were global rather than local modes, and how much plausibility mass did
each study discard?}

The antisymmetric part of the elicited
judgments, currently reported as the diagnostic $A_{kl}$ and otherwise
discarded, carries directional information that a symmetric field cannot use. A
natural extension replaces the Gibbs measure with a non-reversible Markov chain
on $\X$ whose transition kernel is built from the directed judgments,
\begin{equation}
q(x\to x^{(k,a)})\;\propto\;
\exp\Bigl\{\tau^{-1}\bigl[\alpha_k(a)+\textstyle\sum_{l\neq k}g_{l\to k}(x_l,a)\bigr]\Bigr\},
\end{equation}
with single-site updates. Such a chain has a stationary distribution that
coincides with $\pi_{\bth,\tau}$ when judgments are symmetric and departs from
it otherwise, and it supplies what the static framework cannot: transition
plausibilities between scenarios, expected passage times, and a principled notion
of which futures are reachable from the present state rather than merely
coherent. This connects scenario analysis to transition-path theory and, we
suspect, is the most substantial extension available.

For example, Delphi processes generate judgments at several rounds. Coupling round-specific fields
$\bth^{(1)},\bth^{(2)},\dots$ through a state-space prior would let the
plausibility landscape itself be tracked as panel opinion revises, linking this
framework to models of opinion dynamics and latent structure in Delphi
panels \citep{calleo2026} and making it possible to ask
whether rounds converge in the space of futures rather than in the space of
ratings.

Selective inclusion of three-way
potentials, chosen by a sparsity-inducing prior rather than elicited
exhaustively, would relax the pairwise restriction at tolerable elicitation cost.
Relatedly, horseshoe priors on $\bm{g}$ would let the data determine which cells
of the cross-impact matrix are genuinely non-null---effectively, structure
learning for the scenario field.

Because the framework supplies a likelihood, the Fisher information of the
elicitation model can be used prospectively. Combined with the gradient in
Eq.~\eqref{eq:identity}, it predicts how much a new item, asked of a given expert,
would reduce the variance in Eq.~\eqref{eq:deltasd}: which items would most
reduce uncertainty about the scenario ranking? Optimal or adaptive elicitation design is a direct
consequence of having a model, and would address the elicitation-burden limitation of Section~\ref{limit} at its source.

Finally, a calibrated measure over $\X$ makes
scenarios usable in formal decision analysis: expected utility over the
plausibility measure, robust and minimax-regret strategies over its credible set,
and value-of-information calculations for resolving specific descriptors. The
persistent gap between scenario planning and decision analysis has been due in
large part to the absence of probabilities on the scenario space.

\section*{Statements and Declarations}

\subsection*{Funding}
No funding was received to assist with the preparation of this manuscript.

\subsection*{Competing interests}
The authors have no competing interests to declare that are relevant to the
content of this article.

\subsection*{Data and code availability}
All data analyzed in this paper are simulated. The code that generates them and
reproduces every table and figure, together with the stored output of each
experiment, is openly available at \url{https://github.com/yuricalleo/cirf}.
All random seeds are fixed; Appendix~\ref{app:repro} lists the contents of the
repository and the commands that reproduce each result.

\subsection*{Author contributions}
\textbf{Yuri Calleo}: Conceptualization, Methodology, Software, Formal analysis,
Investigation, Visualization, Writing -- original draft, Writing -- review and
editing. \textbf{Simone Di Zio}: Methodology, Validation,
Supervision, Writing -- review and editing.

\subsection*{Use of generative AI and AI-assisted technologies}
During the preparation of this work, the authors used AI to
assist with drafting and revising the manuscript text. The authors
directed the work throughout and reviewed and edited all content. The authors take full responsibility for the content of the publication.

\appendix
\section{Proofs}
\label{app:proofs}

Each result is stated in prose in the main text; the subsections below restate it
as a claim, point back to where it is used, and prove it. Throughout, $\tau>0$ is fixed and $\bth\in\R^{D}$ unless stated otherwise. Recall
$U_{\bth}(x)=\bth^{\top}\bphi(x)$ and
$\pi_{\bth,\tau}(x)=e^{U_{\bth}(x)/\tau}/Z(\bth,\tau)$.

\subsection{Identifiability of the canonical parameterization}
\label{app:ident}

\emph{Claim} (Section~\ref{sec:framework}). For fixed $\tau>0$ the map
$\bth\mapsto\pi_{\bth,\tau}$ restricted to $\Theta_0$ in Eq.~\eqref{eq:chart}
is injective, and every $\bth\in\R^{D}$ has a unique projection
$\Pi_0(\bth)\in\Theta_0$ inducing the same measure.

\emph{Proof.} Two parameters induce the same measure if and only if $U_{\bth}-U_{\bth'}$ is
constant on $\X$. It therefore suffices to show that the only $\bth\in\Theta_0$
with $U_{\bth}\equiv c$ is $\bth=\bm{0}$ (with $c=0$).

Suppose $U_{\bth}(x)=c$ for all $x\in\X$. Fix $k<l$, states $a\neq a'$ of
descriptor $k$ and $b\neq b'$ of descriptor $l$, and a configuration of the
remaining descriptors. Forming the second difference of $U_{\bth}$ in
coordinates $(k,l)$, every term not involving both $k$ and $l$ cancels, leaving:
\begin{equation*}
\beta_{kl}(a,b)-\beta_{kl}(a',b)-\beta_{kl}(a,b')+\beta_{kl}(a',b')=0 .
\end{equation*}
Hence $\beta_{kl}(a,b)=u_{kl}(a)+v_{kl}(b)$ for some functions $u_{kl},v_{kl}$.
Averaging over $b$ and using $\sum_b\beta_{kl}(a,b)=0$ gives
$u_{kl}(a)=-\bar v_{kl}$, a constant; symmetrically $v_{kl}(b)$ is constant, so
$\beta_{kl}$ is constant, and double-centering forces $\beta_{kl}\equiv0$.

With all $\beta_{kl}\equiv0$ we have $\sum_k\alpha_k(x_k)=c$ for all $x$. Taking
first differences in coordinate $k$ gives $\alpha_k(a)=\alpha_k(a')$ for all
$a,a'$, so each $\alpha_k$ is constant, and $\sum_a\alpha_k(a)=0$ forces
$\alpha_k\equiv0$; then $c=0$. Injectivity on $\Theta_0$ follows.

For existence of the projection, write each block as its two-way ANOVA
decomposition,
$\beta_{kl}(a,b)=\tilde\beta_{kl}(a,b)+r_{kl}(a)+c_{kl}(b)+g_{kl}$, where
$\tilde\beta_{kl}$ is double-centered, $r_{kl}(a)=\bar\beta_{kl}(a,\cdot)-g_{kl}$,
$c_{kl}(b)=\bar\beta_{kl}(\cdot,b)-g_{kl}$ and $g_{kl}$ is the block mean.
Absorbing $r_{kl}$ into $\alpha_k$, $c_{kl}$ into $\alpha_l$ and discarding the
constants $g_{kl}$ changes $U_{\bth}$ by a constant only; centering each resulting
$\alpha_k$ likewise. The result lies in $\Theta_0$ and induces the same measure,
and uniqueness follows from injectivity. 

\subsection{\CIB\ consistency and the zero-temperature limit}
\label{app:cib}

\emph{Claim} (Section~\ref{sec:framework}). With $\mathcal{C}$ the
\CIB-consistent set and $\mathcal{M}$ the global maximizers of $U_{\bth}$:
(i) $\mathcal{C}$ is the set of local maxima of $U_{\bth}$ under
single-descriptor moves, and $\mathcal{M}\subseteq\mathcal{C}$;
(ii) $\pi_{\bth,\tau}\to\mathrm{Unif}(\mathcal{M})$ as $\tau\downarrow0$ and
$\to\mathrm{Unif}(\X)$ as $\tau\uparrow\infty$;
(iii) zero-temperature Glauber dynamics has $\mathcal{C}$ as its absorbing set.

\emph{Proof.} \emph{(i)} Let $x^{(k,a)}$ denote $x$ with coordinate $k$ replaced by $a$. Every
term of $U_{\bth}$ that does not involve descriptor $k$ is common to $x$ and
$x^{(k,a)}$, so:
\begin{equation}
\begin{split}
U_{\bth}(x)-U_{\bth}\bigl(x^{(k,a)}\bigr)
&=\Bigl[\alpha_k(x_k)+\sum_{l\neq k}\beta_{kl}(x_k,x_l)\Bigr]
 -\Bigl[\alpha_k(a)+\sum_{l\neq k}\beta_{kl}(a,x_l)\Bigr]\\[2pt]
&=\mathrm{IB}_k(x_k;x_{-k})-\mathrm{IB}_k(a;x_{-k}).
\end{split}
\label{eq:app-ib}
\end{equation}
Thus $U_{\bth}(x)\ge U_{\bth}(x^{(k,a)})$ for all $k,a$---i.e.\ $x$ is a local
maximum under single-descriptor moves---if and only if
$x_k\in\argmax_a\mathrm{IB}_k(a;x_{-k})$ for every $k$, which is exactly \CIB\
consistency. A global maximizer satisfies the inequality for all moves, so
$\mathcal{M}\subseteq\mathcal{C}$; the inclusion is strict whenever the landscape
has a non-global local maximum.

\emph{(ii)} Let $U^\star=\max_x U_{\bth}(x)$ and $\Delta(x)=U^\star-U_{\bth}(x)\ge0$,
with $\Delta(x)=0$ exactly on $\mathcal{M}$. Then:
\begin{equation*}
\pi_{\bth,\tau}(x)
=\frac{e^{-\Delta(x)/\tau}}{\sum_{x'}e^{-\Delta(x')/\tau}}
\xrightarrow[\tau\downarrow0]{}
\frac{\1\{x\in\mathcal{M}\}}{|\mathcal{M}|},
\end{equation*}
since each term with $\Delta>0$ vanishes and each term with $\Delta=0$ equals $1$.
For $\tau\uparrow\infty$, $U_{\bth}(x)/\tau\to0$ uniformly on the finite set $\X$,
so $\pi_{\bth,\tau}\to\mathrm{Unif}(\X)$.

\emph{(iii)} The zero-temperature Glauber dynamics selects, at each step, a
descriptor $k$ and moves to $\argmax_a\mathrm{IB}_k(a;x_{-k})$. By
Eq.~\eqref{eq:app-ib} this is single-site maximization of $U_{\bth}$, which is
greedy ascent, and coincides with sequential \CIB\ succession; a state is
absorbing if and only if no single-site move strictly increases $U_{\bth}$, i.e.\ if and only if it lies in $\mathcal{C}$. Since
$U_{\bth}$ is non-decreasing along trajectories and $\X$ is finite, the dynamics
terminates in $\mathcal{C}$ (up to plateaux, on which ties are broken by
retaining the current state). 

\subsection{Monotonicity of entropy in the temperature}
\label{app:temp}

\emph{Claim} (Section~\ref{sec:framework}). $H(\tau)=H(\pi_{\bth,\tau})$ satisfies
Eq.~\eqref{eq:dHdtau}, with $H(0^+)=\log|\mathcal{M}|$ and $H(\infty)=\log|\X|$.

\emph{Proof.} Write $\beta=1/\tau$ and $\pi_\beta(x)\propto e^{\beta U(x)}$, so that
$\log\pi_\beta(x)=\beta U(x)-\log Z(\beta)$ with
$\tfrac{d}{d\beta}\log Z=\E_\beta[U]$ and
$\tfrac{d}{d\beta}\E_\beta[U]=\Var_\beta(U)$. Then
$H(\beta)=-\beta\E_\beta[U]+\log Z(\beta)$ and
\begin{equation*}
\frac{dH}{d\beta}
=-\E_\beta[U]-\beta\Var_\beta(U)+\E_\beta[U]
=-\beta\Var_\beta(U).
\end{equation*}
Since $d\beta/d\tau=-\tau^{-2}$,
$dH/d\tau=\beta\Var(U)/\tau^{2}=\Var_{\pi_{\bth,\tau}}(U)/\tau^{3}\ge0$, with
equality only if $U$ is $\pi$-a.s.\ constant. The two limits follow from
part (ii) of Appendix~\ref{app:cib}.

\subsection{Independence and total correlation}
\label{app:indep}

\emph{Claim} (Section~\ref{sec:framework}). For $\bth\in\Theta_0$ the descriptors
are mutually independent under $\pi_{\bth,\tau}$ if and only if
$\beta_{kl}\equiv0$ for all $k<l$; equivalently $\mathrm{TC}(\pi)=0$.

\emph{Proof.} If $\beta_{kl}\equiv0$ then $U_{\bth}(x)=\sum_k\alpha_k(x_k)$ and
$\pi_{\bth,\tau}$ factorizes. Conversely, if $\pi_{\bth,\tau}$ factorizes then
$\log\pi_{\bth,\tau}(x)=\sum_kf_k(x_k)$ for some $f_k$, so
$U_{\bth}(x)=\tau\sum_kf_k(x_k)+\text{const}$; the parameter with main effects
$\tau f_k$ and no interactions induces the same measure, and by the
identifiability result (Appendix~\ref{app:ident}) it coincides with the canonical representative of
$\bth$, whence $\beta_{kl}\equiv0$ in $\Theta_0$. The statement for
$\mathrm{TC}(\pi)=\sum_kH(X_k)-H(X)=\KL(\pi\,\|\,\prod_k\pi_k)$ follows because a
Kullback-Leibler divergence vanishes precisely when its arguments agree.

\subsection{The scenario information identity}
\label{app:identity}

\emph{Claim} (Section~\ref{sec:framework}). Eq.~\eqref{eq:identity} holds for
every $x\in\X$.

\emph{Proof.} From $\log\pi_{\bth,\tau}(x)=\tau^{-1}\bth^{\top}\bphi(x)-\log Z(\bth,\tau)$ and:
\begin{equation*}
\nabla_{\bth}\log Z
=\frac{1}{Z}\sum_{x'}\frac{\bphi(x')}{\tau}e^{\bth^{\top}\bphi(x')/\tau}
=\frac{\E_{\pi_{\bth,\tau}}[\bphi(X)]}{\tau}=\frac{\bmu(\bth)}{\tau},
\end{equation*}
we obtain $\nabla_{\bth}\log\pi_{\bth,\tau}(x)=\{\bphi(x)-\bmu(\bth)\}/\tau$.
Differentiating $\nabla_{\bth}\log Z$ once more gives
$\nabla^2_{\bth}\log Z=\Cov_{\pi_{\bth,\tau}}\{\bphi(X)\}/\tau^{2}$, the standard
exponential-family cumulant identities \citep{wainwright2008}. 

\subsection{Posterior asymptotics and plausibility standard errors}
\label{app:bvm}

\emph{Claim} (Section~\ref{sec:method}). Under conditions
\ref{as:reg1}--\ref{as:reg3} below, the posterior of $\bm{g}$ is asymptotically
normal as in Eq.~\eqref{eq:bvm}, that of $\bth$ is asymptotically
$\mathcal{N}(\hat\bth,E^{-1}\bm{V})$, and scenario log-plausibilities satisfy
Eq.~\eqref{eq:delta}.

\emph{Regularity conditions.} Let $\bm{y}_e=(y_{e1},\dots,y_{eI})$ be expert $e$'s response vector and let
$\psi=(\lambda_e,\sigma_e)$ have the fixed mixing distribution $P_\psi$ specified
by Eq.~\eqref{eq:priors}. The marginal likelihood contribution of one expert is:
\begin{equation}
L(\bm{g};\bm{y}_e)=\int \prod_{i:r_{ei}=1}
\Bigl[\Phi\Bigl(\tfrac{c_{y_{ei}}-\lambda g_i}{\sigma}\Bigr)
-\Phi\Bigl(\tfrac{c_{y_{ei}-1}-\lambda g_i}{\sigma}\Bigr)\Bigr]\,dP_\psi(\lambda,\sigma).
\label{eq:marglik}
\end{equation}

\begin{enumerate}[label=(R\arabic*),leftmargin=3em,itemsep=0.3em]
\item\label{as:reg1} \emph{Parameter space.}
$\bm{g}^\star$ lies in the interior of a compact set $\mathcal{G}\subset\R^{I}$,
and $P_\psi$ is supported on $[\underline\lambda,\overline\lambda]\times
[\underline\sigma,\overline\sigma]$ with $0<\underline\lambda$,
$0<\underline\sigma\le\overline\sigma<\infty$, with the scale fixed by
Eq.~\eqref{eq:lamconstraint}.
\item\label{as:reg2} \emph{Sampling.}
Experts' response vectors are i.i.d.\ draws from Eq.~\eqref{eq:marglik}, and the
missingness indicators $r_{ei}$ are independent of $\bm{y}$ given $\bm{g}$ (missing
at random) with $\Prob(r_{ei}=1)>0$ for every $i$.
\item\label{as:reg3} \emph{Information.}
The Fisher information
$\mathcal{I}=\E[\nabla_{\bm{g}}\log L\,\nabla_{\bm{g}}\log L^{\top}]$ at
$\bm{g}^\star$ is finite and positive definite, and the prior on $\bm{g}$ is
positive and continuous in a neighborhood of $\bm{g}^\star$.
\end{enumerate}

\emph{Proof.} Under condition~\ref{as:reg1}, the integrand in Eq.~\eqref{eq:marglik} is bounded
away from $0$ and $1$ and is three times continuously differentiable in $\bm{g}$
with derivatives dominated uniformly on $\mathcal{G}$, so the model is
differentiable in quadratic mean and the log-likelihood admits a locally
asymptotically normal expansion. With conditions~\ref{as:reg2}--\ref{as:reg3},
Theorem~10.1 of \citet{vandervaart1998} applies and yields Eq.~\eqref{eq:bvm}.
The statement for $\bth$ follows because $\bm{g}\mapsto\bth$ is the composition
of the linear symmetrization \eqref{eq:symm} with the linear projection
$\Pi_0$ of Appendix~\ref{app:ident}, hence linear with constant Jacobian $J$;
the posterior of $\bth$ is therefore asymptotically
$\mathcal{N}(\hat\bth,E^{-1}J\mathcal{I}^{-1}J^{\top})$.

\emph{Remark.} Condition~\ref{as:reg1} treats the hyperparameters of $P_\psi$ as fixed, so that
$\lambda_e$ and $\sigma_e$ are integrated out as random effects and no incidental
parameter problem arises: the number of estimated parameters does not grow with
$E$. When the hyperparameters are themselves estimated, the conclusion continues
to hold for the joint parameter under the same conditions, with $\mathcal{I}$
replaced by the information for the extended parameter and $J$ by the
corresponding sub-block of the Jacobian.

\emph{Standard errors.} The map $\bth\mapsto\log\pi_{\bth,\tau}(x)$ is infinitely differentiable on
$\R^{D}$ with gradient $\{\bphi(x)-\bmu(\bth)\}/\tau$ by
Appendix~\ref{app:identity}, and $\bmu$ is continuous. Applying the delta method
to the asymptotic normality of $\bth$ established above gives Eq.~\eqref{eq:delta}.

\subsection{Submodularity of the coverage functional}
\label{app:submod}

\emph{Claim} (Section~\ref{sec:method}). The coverage $F$ in
Eq.~\eqref{eq:coverage} is non-negative, monotone and submodular, so greedy
\kspan\ attains $F(\Xs_k)\ge(1-1/e)\max_{|\Xs|=k}F(\Xs)$.

\emph{Proof.} For fixed $x$ define $h_x(\Xs)=\max_{s\in\Xs}\mathrm{sim}(x,s)$, with
$h_x(\emptyset)=0$. Monotonicity is immediate. For $\mathcal{A}\subseteq
\mathcal{B}\subseteq\X$ and $e\notin\mathcal{B}$,
\begin{equation*}
\begin{aligned}
h_x(\mathcal{A}\cup\{e\})-h_x(\mathcal{A})
&=\bigl[\mathrm{sim}(x,e)-h_x(\mathcal{A})\bigr]_{+}\\
&\ge\bigl[\mathrm{sim}(x,e)-h_x(\mathcal{B})\bigr]_{+}
=h_x(\mathcal{B}\cup\{e\})-h_x(\mathcal{B}),
\end{aligned}
\end{equation*}
because $h_x(\mathcal{A})\le h_x(\mathcal{B})$ and $t\mapsto[\,c-t\,]_+$ is
non-increasing. Thus each $h_x$ is monotone submodular, and
$F=\sum_x\pi(x)h_x$ is a non-negative combination of monotone submodular
functions, hence monotone submodular, with $F(\emptyset)=0$. The greedy
guarantee $F(\Xs_k)\ge(1-1/e)\max_{|\Xs|=k}F(\Xs)$ is
\citet{nemhauser1978}, Theorem~4.1. 

\section{Full conditionals of the Gibbs sampler}
\label{app:sampler}

Write $r_{ei}\in\{0,1\}$ for the response indicator, $n_e=\sum_ir_{ei}$, and
$h_e\in\{1,\dots,G\}$ for expert $e$'s group ($G=1$ in the single-field model).
One sweep of the blocked sampler draws the following in sequence.

\paragraph{1. Latent utilities} For each observed $(e,i)$,
\begin{equation*}
z_{ei}\mid\cdot\;\sim\;
\mathcal{N}\bigl(\lambda_e g^{(h_e)}_i,\;\sigma_e^{2}\bigr)
\;\text{truncated to}\;\bigl(c_{y_{ei}-1},\,c_{y_{ei}}\bigr],
\end{equation*}
sampled by inverse-CDF. Unobserved cells are skipped.

\paragraph{2. Latent judgments} For each group $h$ and item $i$, with
$\mathcal{E}_h=\{e:h_e=h\}$,
\begin{equation*}
g^{(h)}_i\mid\cdot\;\sim\;\mathcal{N}\bigl(v_i\,b_i,\;v_i\bigr),
\qquad
v_i=\Bigl(\tfrac{1}{s^{2}}+\sum_{e\in\mathcal{E}_h}r_{ei}\tfrac{\lambda_e^{2}}{\sigma_e^{2}}\Bigr)^{-1},
\qquad
b_i=\sum_{e\in\mathcal{E}_h}r_{ei}\tfrac{\lambda_e z_{ei}}{\sigma_e^{2}} .
\end{equation*}

\paragraph{3. Expert discrimination} With prior $\mathcal{N}_+(1,\omega^{2})$,
$\omega=0.5$,
\begin{gather*}
\lambda_e\mid\cdot\;\sim\;\mathcal{N}_+\bigl(u_e\,q_e,\;u_e\bigr),\\[2pt]
u_e=\Bigl(\tfrac{1}{\omega^{2}}+\tfrac{1}{\sigma_e^{2}}\sum_i r_{ei}\bigl(g^{(h_e)}_i\bigr)^{2}\Bigr)^{-1},
\qquad
q_e=\tfrac{1}{\omega^{2}}+\tfrac{1}{\sigma_e^{2}}\sum_i r_{ei}\,g^{(h_e)}_i z_{ei}.
\end{gather*}

\paragraph{4. Expert error variance}
\begin{equation*}
\sigma_e^{2}\mid\cdot\;\sim\;\mathrm{Inv\text{-}Gamma}\Bigl(3+\tfrac{n_e}{2},\;
2+\tfrac12\sum_i r_{ei}\bigl(z_{ei}-\lambda_eg^{(h_e)}_i\bigr)^{2}\Bigr).
\end{equation*}

\paragraph{5. Field prior scale}
$\;s^{2}\mid\cdot\sim\mathrm{Inv\text{-}Gamma}\bigl(2+\tfrac{GI}{2},\,
2+\tfrac12\sum_{h,i}(g^{(h)}_i)^{2}\bigr).$

\paragraph{6. Group memberships} (mixture model only).
\begin{equation*}
\Prob(h_e=h\mid\cdot)\;\propto\;
\exp\Bigl\{-\tfrac{1}{2\sigma_e^{2}}\sum_i r_{ei}\bigl(z_{ei}-\lambda_eg^{(h)}_i\bigr)^{2}\Bigr\},
\end{equation*}
using equal mixing weights $\rho_h=1/G$, with expert $1$ anchored to group $1$
to fix labels. A Dirichlet prior on $\bm\rho$ would add the factor $\rho_h$ above
and a conjugate update $\bm\rho\mid\cdot\sim\mathrm{Dirichlet}(1+n_1,\dots,1+n_G)$.

\paragraph{7. Rescaling} Set $c=\bigl(\prod_e\lambda_e\bigr)^{1/E}$ and replace
$\lambda_e\leftarrow\lambda_e/c$, $g^{(h)}_i\leftarrow c\,g^{(h)}_i$, enforcing
Eq.~\eqref{eq:lamconstraint}. The transformation leaves the likelihood invariant
but not the priors, so the normalized chain targets the posterior only
approximately; normalizing stored draws of an unconstrained run is exact. The
numerical difference is negligible (Section~\ref{sec:method} and
Appendix~\ref{app:repro}).

\medskip
Each retained draw is mapped to $\bth^{(t)}\in\Theta_0$ by
Eq.~\eqref{eq:symm} and the projection $\Pi_0$, and then to
$\pi^{(t)}$ by exact enumeration. The cost per sweep is $O(EI)$ and the cost per
retained draw of the downstream measure is $O(|\X|D)$.

\section{Elicitation instrument and ground truth of the illustrative example}
\label{app:case}

\subsection*{Instrument}

Both blocks use the seven-point scale $\{-3,-2,-1,0,+1,+2,+3\}$ with the anchors
\emph{strongly inhibits}, \emph{inhibits}, \emph{weakly inhibits}, \emph{no
effect}, \emph{weakly promotes}, \emph{promotes}, \emph{strongly promotes}. The
cross-impact item is worded as a conditional judgment: \emph{``Assume descriptor
$k$ is in state $a$ in 2040. Relative to a situation in which you know nothing
about descriptor $k$, how does this affect the plausibility that descriptor $l$
is in state $b$?''} The plausibility item asks: \emph{``Considered on its own,
how plausible is state $a$ of descriptor $k$ in 2040?''} Cut-points are fixed at
$c_s=s-3.5$, $s=1,\dots,6$, so that the latent scale is in the units of the
instrument.

\subsection*{Ground truth}

The synthetic panel of Section~\ref{sec:case} is generated from directed
judgments of the multiplicative form
\begin{equation}
g_{k\to l}(a,b)=\kappa\,c_{k\to l}\,v(a)\,v(b),
\qquad v=(-1,0,+1),\quad \kappa=1.55,
\label{eq:truth}
\end{equation}
where $v$ is the ordinal contrast over the three states (ordered as in
Table~\ref{tab:descriptors}) and $c_{k\to l}$ is a directed alignment
coefficient. A positive $c_{k\to l}$ means that high states of $k$ promote high
states of $l$. The full set of non-zero coefficients is given in the replication
file \texttt{code/run\_case\_study.py}; representative values are
$c_{\text{car}\to\text{PT}}=-1.15$,
$c_{\text{urban}\to\text{car}}=-1.30$,
$c_{\text{climate}\to\text{energy}}=+1.20$ and
$c_{\text{climate}\to\text{sharing}}=+0.75$. Deliberate asymmetries are included,
for example $c_{\text{governance}\to\text{automation}}=+0.80$ against
$c_{\text{automation}\to\text{governance}}=+0.30$.

The two schools of thought differ only in three coefficients, all involving
vehicle automation:
\begin{equation*}
\begin{array}{lrrr}
\toprule
 & c_{\text{auto}\to\text{car}} & c_{\text{car}\to\text{auto}} & c_{\text{auto}\to\text{urban}} \\
\midrule
\text{School A (18 experts, ``shared-fleet'')}   & -0.95 & -0.60 & +0.25 \\
\text{School B (12 experts, ``induced-demand'')} & +1.00 & +0.65 & -0.90 \\
\bottomrule
\end{array}
\end{equation*}
All other coefficients are shared between the two schools.
The pooled reference field against which recovery is measured is the
membership-weighted average $0.6\,\bm{g}^{(A)}+0.4\,\bm{g}^{(B)}$. Expert
discriminations are drawn with $\mathrm{sd}(\log\lambda_e)=0.45$, error scales
from $\mathrm{Inv\text{-}Gamma}(2.2,2.0)$, and $8\%$ of items are missing
completely at random.

\section{Reproducibility}
\label{app:repro}

\subsection*{Software and contents}

All results were produced with Python 3 (NumPy 2.4, SciPy 1.17, Matplotlib 3.10)
on a single CPU core. The repository contains the files listed in
Table~\ref{tab:repro}.

\begin{table}[h]
\centering
\small
\caption{Contents of the replication repository.}
\label{tab:repro}
\footnotesize
\begin{tabular}{ll}
\toprule
Path & Contents \\
\midrule
\texttt{code/cirf/core.py} & scenario space, Gibbs measure, canonical projection,\\
 & \CIB\ test, information diagnostics, \kspan, delta method \\
\texttt{code/cirf/elicitation.py} & rater model, panel simulation, Gibbs sampler \\
\texttt{code/run\_simulation.py} & delta-method check and \kspan\ comparison \\
\texttt{code/run\_robustness.py} & recovery at $R=100$, ablation, misspecification \\
\texttt{code/run\_sensitivity.py} & temperature and ordinal-scale sensitivity \\
\texttt{code/run\_case\_study.py} & urban mobility example and ground truth \\
\texttt{code/run\_diagnostics.py} & multi-chain convergence diagnostics \\
\texttt{code/make\_outputs.py} & figures and tables of Sections~\ref{sec:case} \\
\texttt{code/make\_outputs2.py} & figures and tables of
  Sections~\ref{sec:sim}, \ref{sec:ablation}, \ref{sec:sensitivity} \\
\texttt{code/tests/smoke\_test.py} & verification of the analytical identities \\
\texttt{code/tests/rescale\_check.py} & in-loop versus post-hoc normalization \\
\texttt{results/}, \texttt{figures/}, \texttt{tables/} & stored outputs \\
\bottomrule
\end{tabular}
\end{table}

All random seeds are fixed in the scripts, and the full pipeline runs in
approximately fifty minutes on one core. Total computational effort underlying
Section~\ref{sec:results}: $1{,}607$ posterior fits, comprising $500$ for the
recovery arm, $480$ for the ablation, $480$ for the misspecification scenarios,
$120$ for the ordinal-scale experiment, $20$ for the rescaling check, one for
the delta-method check, two for the example (single field and mixture) and four
diagnostic chains; the \kspan\ comparison uses $300$ directly simulated
landscapes and requires no fitting. The check of the rescaling step
(Section~\ref{sec:method}) used ten replicate panels with $K=6$ and $E=20$, each
fitted both with in-loop rescaling and with post-hoc normalization of stored
draws; the paired Kullback--Leibler divergences differed by at most $0.0006$
nats (mean $0.0001$) and the coverages were $0.939$ and $0.941$.

\subsection*{Verification of the analytical results}

The script \texttt{tests/smoke\_test.py} checks each analytical claim numerically
on a $K=5$ system:

\begin{enumerate}[leftmargin=1.5em,itemsep=0.15em]
\item \emph{Identifiability} (Appendix~\ref{app:ident}): the canonical projection leaves
$\pi_{\bth,\tau}$ unchanged to $5.6\times10^{-17}$ in maximum absolute deviation.
\item \emph{\CIB\ embedding, part (i)} (Appendix~\ref{app:cib}): the set returned by the impact-balance
test coincides exactly with the set of local maxima of $U_{\bth}$ obtained by
brute-force enumeration of all single-site moves.
\item \emph{Scenario information identity} (Appendix~\ref{app:identity}): the analytical gradient agrees with a
central finite difference of $\log\pi_{\bth,\tau}(x)$ to eight decimal places.
\item \emph{Submodularity} (Appendix~\ref{app:submod}): greedy \kspan\ coverage is verified
to be non-decreasing with diminishing increments, and to exceed top-$k$ coverage
on the test field.
\end{enumerate}

\subsection*{Convergence}

For the example, four independent chains of $3{,}000$ sweeps ($1{,}500$
discarded, thinned by $3$) give a maximum split-$\hat R$ (classical version,
without the rank normalization of \citealt{vehtari2021}) of $1.005$ across all
$528$ item parameters, with all values below $1.01$; the maximum split-$\hat R$
for the expert discriminations is $1.003$ and for the log-plausibilities of the
twenty leading scenarios $1.003$. The minimum effective sample size is $1{,}632$
for item parameters; for the leading scenarios' log-plausibilities the
autocorrelation is negligible and the effective sample size equals the $2{,}000$
retained draws. Production runs use $8{,}000$ sweeps with $3{,}000$
discarded and thinning by $5$, giving $1{,}000$ retained draws.

\bibliographystyle{plainnat}
\bibliography{biblio}

\begin{thebibliography}{25}
\providecommand{\natexlab}[1]{#1}
\providecommand{\url}[1]{\texttt{#1}}
\expandafter\ifx\csname urlstyle\endcsname\relax
  \providecommand{\doi}[1]{doi: #1}\else
  \providecommand{\doi}{doi: \begingroup \urlstyle{rm}\Url}\fi

\bibitem[Albert and Chib(1993)]{albert1993}
James~H. Albert and Siddhartha Chib.
\newblock Bayesian analysis of binary and polychotomous response data.
\newblock \emph{Journal of the American Statistical Association}, 88\penalty0
  (422):\penalty0 669--679, 1993.

\bibitem[Besag(1974)]{besag1974}
Julian Besag.
\newblock Spatial interaction and the statistical analysis of lattice systems.
\newblock \emph{Journal of the Royal Statistical Society, Series B},
  36\penalty0 (2):\penalty0 192--236, 1974.

\bibitem[Besag(1975)]{besag1975}
Julian Besag.
\newblock Statistical analysis of non-lattice data.
\newblock \emph{Journal of the Royal Statistical Society, Series D},
  24\penalty0 (3):\penalty0 179--195, 1975.

\bibitem[Calleo et~al.(2026)Calleo, Di~Zio, and Maturo]{calleo2026}
Yuri Calleo, Simone Di~Zio, and Fabrizio Maturo.
\newblock Community detection in small-sample ordinal regimes: A benchmarking
  framework for {D}elphi data.
\newblock \emph{Statistical Methods \& Applications}, 2026.

\bibitem[Geman and Geman(1984)]{geman1984}
Stuart Geman and Donald Geman.
\newblock Stochastic relaxation, {G}ibbs distributions, and the {B}ayesian
  restoration of images.
\newblock \emph{IEEE Transactions on Pattern Analysis and Machine
  Intelligence}, 6\penalty0 (6):\penalty0 721--741, 1984.

\bibitem[Godet(2000)]{godet2000}
Michel Godet.
\newblock The art of scenarios and strategic planning: Tools and pitfalls.
\newblock \emph{Technological Forecasting and Social Change}, 65\penalty0
  (1):\penalty0 3--22, 2000.

\bibitem[Gordon and Hayward(1968)]{gordon1968}
Theodore~J. Gordon and H.~Hayward.
\newblock Initial experiments with the cross impact matrix method of
  forecasting.
\newblock \emph{Futures}, 1\penalty0 (2):\penalty0 100--116, 1968.

\bibitem[Helmer(1981)]{helmer1981}
Olaf Helmer.
\newblock Reassessment of cross-impact analysis.
\newblock \emph{Futures}, 13\penalty0 (5):\penalty0 389--400, 1981.

\bibitem[Hinton(2002)]{hinton2002}
Geoffrey~E. Hinton.
\newblock Training products of experts by minimizing contrastive divergence.
\newblock \emph{Neural Computation}, 14\penalty0 (8):\penalty0 1771--1800,
  2002.

\bibitem[Jaynes(1957)]{jaynes1957}
Edwin~T. Jaynes.
\newblock Information theory and statistical mechanics.
\newblock \emph{Physical Review}, 106\penalty0 (4):\penalty0 620--630, 1957.

\bibitem[Jetter and Kok(2014)]{jetter2014}
Antonie~J. Jetter and Kasper Kok.
\newblock Fuzzy cognitive maps for futures studies---a methodological
  assessment of concepts and methods.
\newblock \emph{Futures}, 61:\penalty0 45--57, 2014.

\bibitem[Kulesza and Taskar(2012)]{kulesza2012}
Alex Kulesza and Ben Taskar.
\newblock Determinantal point processes for machine learning.
\newblock \emph{Foundations and Trends in Machine Learning}, 5\penalty0
  (2--3):\penalty0 123--286, 2012.

\bibitem[Neal(2001)]{neal2001}
Radford~M. Neal.
\newblock Annealed importance sampling.
\newblock \emph{Statistics and Computing}, 11\penalty0 (2):\penalty0 125--139,
  2001.

\bibitem[Nemhauser et~al.(1978)Nemhauser, Wolsey, and Fisher]{nemhauser1978}
George~L. Nemhauser, Laurence~A. Wolsey, and Marshall~L. Fisher.
\newblock An analysis of approximations for maximizing submodular set
  functions---{I}.
\newblock \emph{Mathematical Programming}, 14\penalty0 (1):\penalty0 265--294,
  1978.

\bibitem[Panula-Ontto and Piirainen(2018)]{panula2018}
Juha Panula-Ontto and Kalle~A. Piirainen.
\newblock {EXIT}: An alternative approach for structural cross-impact modeling
  and analysis.
\newblock \emph{Technological Forecasting and Social Change}, 137:\penalty0
  89--100, 2018.
\newblock \doi{10.1016/j.techfore.2018.06.046}.

\bibitem[Potts(1952)]{potts1952}
Renfrey~B. Potts.
\newblock Some generalized order-disorder transformations.
\newblock \emph{Mathematical Proceedings of the Cambridge Philosophical
  Society}, 48\penalty0 (1):\penalty0 106--109, 1952.

\bibitem[Ritchey(2006)]{ritchey2006}
Tom Ritchey.
\newblock Problem structuring using computer-aided morphological analysis.
\newblock \emph{Journal of the Operational Research Society}, 57\penalty0
  (7):\penalty0 792--801, 2006.

\bibitem[Roponen and Salo(2023)]{roponen2023}
Juho Roponen and Ahti Salo.
\newblock A probabilistic cross-impact methodology for explorative scenario
  analysis.
\newblock \emph{Futures \& Foresight Science}, 2023.
\newblock \doi{10.1002/ffo2.165}.

\bibitem[Tapio(2003)]{tapio2003}
Petri Tapio.
\newblock Disaggregative policy {D}elphi: Using cluster analysis as a tool for
  systematic scenario formation.
\newblock \emph{Technological Forecasting and Social Change}, 70\penalty0
  (1):\penalty0 83--101, 2003.

\bibitem[van~der Vaart(1998)]{vandervaart1998}
Aad~W. van~der Vaart.
\newblock \emph{Asymptotic Statistics}.
\newblock Cambridge University Press, Cambridge, 1998.

\bibitem[Vehtari et~al.(2021)Vehtari, Gelman, Simpson, Carpenter, and
  B{\"u}rkner]{vehtari2021}
Aki Vehtari, Andrew Gelman, Daniel Simpson, Bob Carpenter, and Paul-Christian
  B{\"u}rkner.
\newblock Rank-normalization, folding, and localization: An improved
  $\widehat{R}$ for assessing convergence of {MCMC}.
\newblock \emph{Bayesian Analysis}, 16\penalty0 (2):\penalty0 667--718, 2021.

\bibitem[Wainwright and Jordan(2008)]{wainwright2008}
Martin~J. Wainwright and Michael~I. Jordan.
\newblock Graphical models, exponential families, and variational inference.
\newblock \emph{Foundations and Trends in Machine Learning}, 1\penalty0
  (1--2):\penalty0 1--305, 2008.

\bibitem[Weimer-Jehle(2006)]{weimer2006}
Wolfgang Weimer-Jehle.
\newblock Cross-impact balances: A system-theoretical approach to cross-impact
  analysis.
\newblock \emph{Technological Forecasting and Social Change}, 73\penalty0
  (4):\penalty0 334--361, 2006.
\newblock \doi{10.1016/j.techfore.2005.06.005}.

\bibitem[Weimer-Jehle(2023)]{weimer2023}
Wolfgang Weimer-Jehle.
\newblock \emph{Cross-Impact Balances ({CIB}) for Scenario Analysis:
  Fundamentals and Implementation}.
\newblock Contributions to Management Science. Springer, Cham, 2023.
\newblock \doi{10.1007/978-3-031-27230-1}.

\bibitem[Zwicky(1969)]{zwicky1969}
Fritz Zwicky.
\newblock \emph{Discovery, Invention, Research through the Morphological
  Approach}.
\newblock Macmillan, New York, 1969.

\end{thebibliography}

\end{document}